\documentclass[journal]{IEEEtran}

\usepackage{cite}
\usepackage{amsmath,amssymb,amsfonts,amsthm}
\usepackage{graphicx}
\usepackage{booktabs,multirow,tabularx}
\usepackage[hidelinks,hypertexnames=false]{hyperref}

\newtheorem{proposition}{Proposition}
\theoremstyle{definition}
\newtheorem{remark}{Remark}
\theoremstyle{plain}

\begin{document}

\title{Observing More with Few Active Elements: Exploiting Interconnections for Low-Overhead Channel Estimation in Semi-Passive BD-RIS}

\author{Binggui Zhou,~\IEEEmembership{Member,~IEEE},
        Yiyang Peng,
        and Bruno Clerckx,~\IEEEmembership{Fellow,~IEEE}
\thanks{Binggui Zhou is with the Department of Computer Science, Delft University of Technology, Delft 2628 CD, The Netherlands (e-mail: bingguizhou@tudelft.nl). This work was conducted when Binggui Zhou was with the Department of Electrical and Electronic Engineering, Imperial College London, London SW7 2AZ, United Kingdom.}        
\thanks{Yiyang Peng and Bruno Clerckx are with the Department of Electrical and Electronic Engineering, Imperial College London, London SW7 2AZ, United Kingdom (e-mails:\{yiyang.peng22,~b.clerckx\}@imperial.ac.uk).}
}

\maketitle

\begin{abstract}
Beyond-diagonal reconfigurable intelligent surfaces (BD-RIS) employ tunable element interconnections to substantially enhance their wave manipulation capabilities compared with diagonal RIS (D-RIS). However, acquiring accurate channel information to realize these benefits remains challenging. By equipping a subset of RIS elements with radio frequency (RF) chains, semi-passive RIS enables separate estimation of the base station (BS)-RIS and RIS-user equipment (UE) channels without directly estimating the high-dimensional cascaded channel. In this paper, we demonstrate that BD-RIS element interconnections offer a distinct advantage for semi-passive BD-RIS channel estimation. Unlike semi-passive D-RIS, where each active element directly observes only its own channel, semi-passive BD-RIS enables each active element to acquire information about multiple passive-element channels by coupling their responses into locally received pilots through element interconnections. This synergy between local pilot reception and element interconnections provides richer spatial channel observations with only a few active elements, reducing reliance on channel priors for recovering passive-element responses. To limit both RF-chain and interconnection hardware costs, we investigate how active-element placement and interconnection architecture jointly affect channel estimation performance. We show that suitably distributing active elements across the RIS aperture and interconnecting them with passive elements can enable accurate channel estimation even with sparse interconnections. For wideband multiple-input multiple-output orthogonal frequency-division multiplexing (MIMO-OFDM) systems, we further develop a spatial-frequency interleaved pilot scheme and an architecture-aware spatial-frequency deep unfolding (ASFDU) algorithm for low-overhead channel estimation. ASFDU iteratively refines channel estimates using the received pilots and known BD-RIS configurations, while exploiting the BD-RIS interconnection pattern and spatial-frequency channel correlations to recover unobserved channel coefficients. Numerical results show that, with jointly designed active-element placement and interconnection architecture, ASFDU can effectively exploit even sparse BD-RIS interconnections to achieve accurate channel estimation with low training overhead and circuit complexity.
\end{abstract}


\section{Introduction}
Reconfigurable intelligent surface (RIS) enhances future wireless networks by dynamically shaping electromagnetic environments to improve signal quality, coverage, and spectral and energy efficiency \cite{direnzo2020smart, huang2019reconfigurable}. Beyond-diagonal RIS (BD-RIS) extends the diagonal phase-shift control of conventional diagonal RIS (D-RIS) through tunable element interconnections \cite{shen2022modeling,li2023diagonal}, thereby enhancing wave manipulation capabilities and offering greater flexibility in beamforming, interference management, and coverage enhancement \cite{nerini2024diagonal,wu2025beyonddiagonal,zhou2026beyonddiagonal,shen2026active}.

Accurate channel estimation is essential for realizing the degrees-of-freedom and beamforming gains of RIS. Fully-passive RIS lacks baseband signal processing capabilities, making it difficult to separately acquire the channels from the base station (BS) to the RIS and from the RIS to the user equipment (UE). Consequently, most existing works resort to estimating the equivalent cascaded  BS-RIS-UE channel \cite{li2024channel, wang2025lowoverhead}. However, conventional cascaded channel estimation frameworks developed for D-RIS are not directly compatible with BD-RIS. The diagonal phase-shift matrix of D-RIS allows the reflection coefficients to be collected into an independent vector. This enables conventional estimation techniques to rely on element-wise independence (e.g., using ON/OFF-based reflection pattern designs) or exploit the uncoupled spatial array responses to formulate compressive sensing problems over angular-domain sparse dictionaries \cite{yang2020intelligent, he2021channel, wang2020compressed}. In contrast, the non-diagonal scattering matrix of BD-RIS introduces cross-element channel terms that are absent from this diagonal-reflection observation model. Moreover, while the cascaded channel dimension in D-RIS scales linearly with the number of reflecting elements $N_I$, the non-diagonal coupling in BD-RIS forces the equivalent cascaded channel, denoted as $\mathbf{Q} \in \mathbb{C}^{N_T N_R \times N_I^2}$, to scale quadratically with $N_I$, where $N_T$ and $N_R$ denote the number of antennas at the BS and UE, respectively. The symmetry of the scattering matrix of a reciprocal BD-RIS allows channel terms associated with the same scattering coefficient to be combined into a reduced-coefficient cascaded channel with $N_I(N_I+1)/2$ columns~\cite{peng2026joint}, yet its dimension still scales quadratically with $N_I$. Recovering this representation without exploiting its structure incurs substantial pilot overhead, as illustrated by the least-squares (LS) framework in~\cite{li2024channel}.

To mitigate this overhead, structural and tensor decomposition-based methods have been proposed \cite{wang2025lowoverhead,dealmeida2025channel,ginige2025efficient}. Specifically, \cite{wang2025lowoverhead} exploits the common BS-RIS link to represent cascaded channels through reference channels and scaling coefficients, achieving training overhead of the same order as D-RIS under their framework. Tensor decomposition-based methods \cite{dealmeida2025channel,ginige2025efficient} leverage the multilinear structure of the received pilots and exploit block Tucker factorizations to decouple individual channel matrices, while the separated channel matrices may retain scaling ambiguities.\footnote{The decoupled individual channel matrices obtained via tensor decomposition-based methods suffer from inherent scaling ambiguities, since each decomposed factor is only identifiable up to an arbitrary complex scaling factor. Consequently, although the cascaded channel can still be reconstructed correctly, the individual BS-RIS and RIS-UE channels cannot be uniquely identified, limiting their applicability in scenarios where explicit knowledge of the individual channel state information (CSI) is required, such as channel calibration, multi-user tracking, and two-timescale CSI acquisition.}

Despite these advances, existing fully-passive BD-RIS channel estimation methods still present two limitations. \textit{First}, they typically require pilot transmissions under numerous BD-RIS scattering matrix configurations to estimate the cascaded channel from BS or UE observations, since the RIS itself lacks pilot reception capabilities. \textit{Second}, prior works either assume a completely blocked direct BS-UE channel \cite{dealmeida2025channel,ginige2025efficient} or subtract a separately estimated direct-channel contribution before cascaded-channel recovery \cite{li2024channel,wang2025lowoverhead}. Residual direct-channel estimation errors after this subtraction can be comparable to or stronger than the cascaded channel contribution to the received pilots under substantial two-hop attenuation, impairing cascaded-channel recovery.

\begin{figure}[!t]
\centering
\includegraphics[width=\columnwidth]{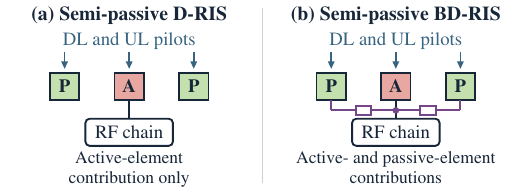}
\caption{Illustration of local pilot reception under downlink (DL) and uplink (UL) pilot transmissions, with the same active-element placement in (a) semi-passive D-RIS and (b) the proposed semi-passive BD-RIS. A and P denote active and passive elements, respectively. Each panel shows one radio frequency (RF) chain. The purple lines represent BD-RIS interconnections.}
\label{fig:ris_sensing_comparison}
\end{figure}

To alleviate these limitations while limiting the cost of radio frequency (RF) chains, semi-passive RIS equips only a subset of elements with RF chains (i.e., active elements) for local pilot reception, enabling separate estimation of the BS-RIS and RIS-UE channels. In a semi-passive D-RIS, as shown in Fig.~\ref{fig:ris_sensing_comparison}(a), only the channel responses associated with these active elements are directly observed, while those associated with passive elements must be inferred using spatial-correlation-based interpolation~\cite{lee2023channel} or compressive-sensing-based sparse channel recovery~\cite{taha2021enabling}. These methods may become unreliable when spatial correlations are weak or angular-domain sparsity is limited. The resulting reduction in RF-chain cost comes at the expense of leaving more passive-element responses to be inferred from limited observations, potentially degrading channel estimation accuracy.

In contrast to semi-passive D-RIS, BD-RIS interconnections couple passive-element channel responses into the pilot observations at active elements, as illustrated in Fig.~\ref{fig:ris_sensing_comparison}(b). Beyond the increased wave manipulation flexibility emphasized in existing BD-RIS studies, these interconnections offer a distinct benefit for channel estimation: by enabling each active element to acquire information about multiple passive-element channels, BD-RIS can reduce the number of active elements required to achieve a given estimation accuracy. This synergy between local pilot reception and BD-RIS interconnections enables richer spatial channel observations with a limited number of RF chains.

To achieve accurate channel estimation while limiting both RF-chain cost and interconnection hardware cost, two design aspects are important: where to place the active elements and how to interconnect the RIS elements. Distributing active elements across the RIS aperture helps capture spatial channel variations, while interconnecting them with passive elements allows more channel responses to contribute to the pilot observations. However, adding interconnections increases circuit complexity. Fully-connected BD-RIS interconnects every pair of elements, and thus the required number of tunable admittance components (TACs) grows quadratically with $N_I$~\cite{li2023diagonal}. This quadratic growth in circuit complexity has motivated graph-inspired architectures, such as tridiagonal and arrowhead architectures, for fully-passive BD-RIS to reduce circuit complexity (i.e., the total number of TACs) while maintaining beamforming gains~\cite{nerini2024diagonal}. In this work, we show that these sparse interconnection architectures can also enable efficient channel estimation by suitably placing active elements within their corresponding graphs. To this end, we investigate active-element placement in single-connected, fully-connected, tridiagonal, and arrowhead architectures.

The benefits of semi-passive BD-RIS architectures for channel acquisition depend on how effectively the coupled channel responses can be recovered from limited local pilot observations. Although data-driven deep learning models~\cite{ye2018power,zhou2024pay,zhou2025lowoverhead} offer powerful nonlinear mapping capabilities, they do not explicitly exploit the known physical observation model. Model-driven deep learning, particularly deep unfolding that maps iterative algorithms onto neural network layers~\cite{he2020modeldriven,tsai2022lowcomplexity,tsai2024deep}, can explicitly exploit the known physical coupling between active and passive elements to refine passive-element channel estimates using local pilot observations.

However, deep unfolding alone does not ensure that nonlinear refinement fully exploits dependencies among unknown signal components. Componentwise nonlinear refinement updates each component from its own intermediate observation without directly using other intermediate estimates, even when the physical update accounts for coupling in the observation model. Graph neural networks (GNNs) provide a mechanism for joint refinement, as graph message passing exchanges features among components and can exploit residual dependencies that remain after the physical update \cite{he2024message}. For semi-passive BD-RIS, the graph representing the physical interconnections between RIS elements (referred to as the hardware graph) provides a natural structural prior for spatial feature aggregation. However, spatial channel correlations are not restricted to physical interconnections, motivating the exploitation of information from spatially distributed active elements beyond graph neighborhoods. Furthermore, the distinct observation mechanisms of active and passive elements motivate differentiated refinement of their channel estimates.

For semi-passive BD-RIS channel estimation in wideband multiple-input multiple-output (MIMO) orthogonal frequency-division multiplexing (OFDM) systems, pilot training must distinguish the channel responses of multiple transmit ports across subcarriers. Repeating complete multiport training for each scattering matrix configuration can incur substantial time-frequency overhead. This motivates complementary pilot allocations across transmit ports and subcarriers over different scattering matrix configurations, as well as the exploitation of frequency-domain channel correlations alongside spatial refinement for channel recovery.

Motivated by these considerations, we investigate how semi-passive BD-RIS can enable low-overhead channel estimation by exploiting its element interconnections for local pilot reception. We develop the associated analytical framework and wideband channel estimation methods, and evaluate their performance in terms of estimation accuracy, training overhead, and hardware cost. The major contributions of this paper are summarized as follows:

\begin{enumerate}

\item We introduce a new channel estimation paradigm that exploits BD-RIS element interconnections beyond their conventional role in wave manipulation. By equipping only a subset of BD-RIS elements with RF chains, the proposed semi-passive BD-RIS enables separate estimation of the BS-RIS and RIS-UE channels without directly estimating the high-dimensional cascaded channel. Unlike semi-passive D-RIS, BD-RIS interconnections couple passive-element channel responses into local pilot observations at active elements, reducing reliance on channel priors for recovering passive-element responses and providing richer spatial channel observations with a limited number of RF chains.

\item We develop an analytical framework to characterize the tradeoff between channel estimation performance and hardware cost as the active-element count, active-element placement, and BD-RIS interconnection architecture vary. In Proposition~\ref{prop:state_observability}, we derive a lower bound on the number of scattering matrix configurations required for unstructured channel recovery under full-row-rank per-subcarrier pilots, and show that this bound is attainable for the fully-connected architecture with matched RF inputs and independently tunable, purely susceptive active-passive and passive-passive interconnections and passive self-admittances that can approach zero. We further characterize how active-element placement and interconnection architecture jointly determine spatial sampling and active-passive connectivity, and quantify the associated hardware cost in terms of RF chains and TACs.

\item For wideband MIMO-OFDM systems, we design a spatial-frequency interleaved pilot scheme that distributes pilot transmissions across transmit ports and subcarriers over different scattering matrix configurations, requiring only one downlink and one uplink OFDM symbol per configuration. We further develop architecture-aware spatial-frequency deep unfolding (ASFDU) to recover individual channels from the resulting incomplete spatial-frequency observations. ASFDU uses received pilot signals together with known pilot sequences and BD-RIS scattering matrix configurations to iteratively refine channel estimates. Specifically, spatial refinement combines BD-RIS interconnection-guided feature aggregation with information sharing across active-element observations, using separate transformations for active and passive elements. Frequency refinement employs parallel dilated convolutions to capture channel correlations across subcarriers at multiple scales. Moreover, separate estimation of the BS-RIS and RIS-UE channels enables cascaded channel reconstruction without first subtracting an estimated direct BS-UE channel, avoiding the propagation of direct-channel estimation errors into cascaded channel recovery.

\item We evaluate the proposed designs using time-varying channel realizations from Third Generation Partnership Project (3GPP) clustered delay line (CDL) models~\cite{3gpp2022tr38901}. The spatial-frequency interleaved pilot scheme improves the BS-RIS and RIS-UE channel normalized mean squared errors (NMSEs) by $1.6$ and $1.7$ dB, respectively, over the 3GPP standard pilot scheme at $20$ dB signal-to-noise ratio (SNR). At the same SNR, ASFDU reduces the BS-RIS and RIS-UE channel NMSEs by around $10$ and $9$ dB, respectively, compared with the evaluated graph-based baseline under identical pilot observations. The proposed framework also achieves more accurate cascaded channel estimation than the fully-passive least-squares (LS) and linear minimum mean-square error (LMMSE) baselines, requiring only $448$ pilot resource elements (REs) over $12$ OFDM symbol durations. By comparison, the fully-passive LS and LMMSE baselines require $101,568$ and $24,576$ pilot REs over $1,058$ and $256$ OFDM symbol durations, respectively. The numerical results also show that reducing the active-element count increases reliance on channel extrapolation, and demonstrate that spatially distributed active observations remain beneficial even with dense interconnections. For sparse-connected architectures, both the number of active-passive interconnections and their distribution across active elements affect channel estimation performance. In particular, at the same active-element count, the tridiagonal architecture with uniform placement achieves RIS-related channel NMSEs within $1$ dB of the uniformly placed fully-connected semi-passive BD-RIS, while requiring $88.1\%$ fewer TACs over the considered SNR range.

\end{enumerate}

\textit{Organization}: The remainder of this paper is organized as follows. In Section~\ref{Sec. Sys.}, we present the semi-passive BD-RIS system model, examine active-element placement and interconnection architectures, and formulate the training overhead. In Section \ref{Sec. Training}, we present the pilot training protocol and the spatial-frequency interleaved pilot scheme. In Section \ref{Sec. Framework}, we propose ASFDU for separate wideband channel estimation. In Section \ref{Sec. Sim.}, simulation results evaluate the proposed pilot scheme, the number and placement of active elements and the interconnection architecture, and comparisons with existing methods. Finally, we conclude this work in Section \ref{Sec. Con.}.

\textit{Notation}: Underlined bold uppercase letter $\underline{\mathbf{A}}$, bold uppercase letter $\mathbf{A}$, and bold lowercase letter $\mathbf{a}$ represent a tensor, a matrix, and a vector, respectively. Calligraphic uppercase letter $\mathcal{A}$ represents a set, and $|\mathcal{A}|$ denotes its cardinality. $\mathbf{A}_{i,:}$, $\mathbf{A}_{:,j}$, and $[\mathbf{A}]_{i,j}$ denote the $i$-th row, the $j$-th column, and the corresponding matrix entry, respectively. $(\cdot)^T$, $(\cdot)^H$, $(\cdot)^{-1}$, and $(\cdot)^\dagger$ denote transpose, conjugate transpose, matrix inverse, and the Moore-Penrose pseudoinverse, respectively. $\mathbb{R}$ and $\mathbb{C}$ denote the sets of real and complex numbers, respectively. $\mathbf{I}_N$ and $\mathbf{0}$ denote the $N$-dimensional identity matrix and an all-zero matrix or vector of appropriate dimensions, respectively. $\lfloor\cdot\rfloor$, $\lceil\cdot\rceil$, and $\bmod$ denote the floor function, ceiling function, and modulo operation, respectively. $\|\cdot\|_F$ and $\operatorname{vec}(\cdot)$ denote the Frobenius norm and column-wise vectorization, respectively. $\mathcal{CN}(\mathbf{m},\mathbf{C})$ denotes a complex Gaussian distribution with mean $\mathbf{m}$ and covariance matrix $\mathbf{C}$. $\circ$ and $\otimes$ denote the Hadamard and Kronecker products, respectively, $\mathbf{1}_N$ is the all-one vector of length $N$, and $\mathrm{j}=\sqrt{-1}$ is the imaginary unit.

\section{Semi-Passive BD-RIS: System Model and Training Overhead}\label{Sec. Sys.}

\subsection{Semi-Passive BD-RIS and Multiport Channel Modeling}\label{Sec. Semi}

\begin{figure}[!t]
\centering
\includegraphics[width=\columnwidth]{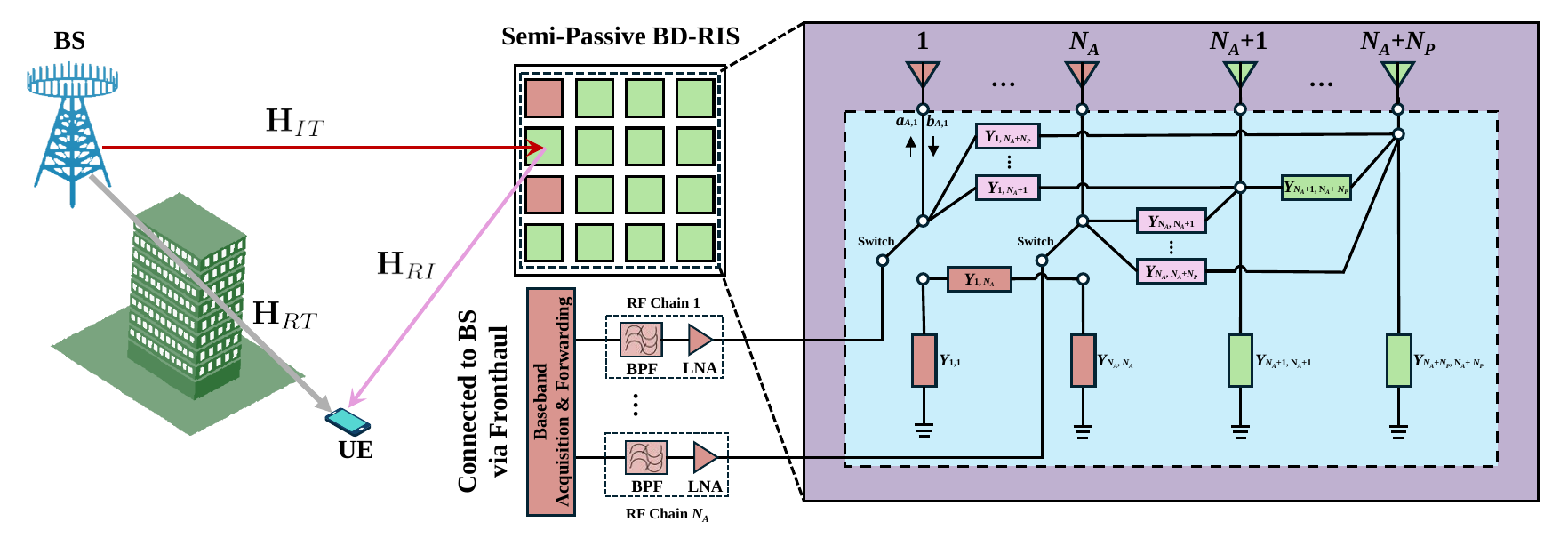}
\caption{The semi-passive BD-RIS-assisted communication system. The switches connect each active element to its corresponding RF chain, each including a bandpass filter (BPF) and a low-noise amplifier (LNA), in the receive mode and disconnect the RF chain in the reflective mode.}
\label{system}
\end{figure}

We consider a semi-passive BD-RIS-assisted single-user (SU) MIMO-OFDM system operating over $M$ subcarriers.\footnote{Following established RIS channel estimation frameworks \cite{sun2025powermeasurementbased, yang2020intelligent, zheng2020intelligent}, we assume a frequency-flat scattering matrix for the semi-passive BD-RIS over the operating bandwidth. The subsequent multiport channel modeling is performed on a per-subcarrier basis using a narrowband equivalent model, while the propagation channels can vary across subcarriers.} As illustrated in Fig. \ref{system}, the system comprises a BS equipped with $N_T$ antennas, a UE equipped with $N_R$ antennas, and a semi-passive BD-RIS consisting of $N_I=N_A+N_P$ elements, where $N_A$ and $N_P$ denote the number of active elements and passive elements, respectively. The $N_A$ active elements can operate in either the receive mode or the reflective mode. 

Let $\mathcal{A}$ and $\mathcal{P}$ denote the index sets of the active and passive elements, respectively, satisfying $|\mathcal{A}| = N_A$, $|\mathcal{P}| = N_P$, and $\mathcal{A} \cup \mathcal{P} = \{1, \ldots, N_I\}$. The $N_I$-element semi-passive BD-RIS can be modeled as $N_I$ antennas connected to an $N_I$-port reconfigurable impedance network characterized by its admittance matrix $\mathbf{Y} \in \mathbb{C}^{N_I \times N_I}$. When working in the receive mode, each active element $a \in \mathcal{A}$ is connected to an RF chain with input admittance $Y_{\text{RF}, a}$ to receive signals.\footnote{The received pilot signals are downconverted to baseband and forwarded to the BS through a dedicated wired or fiber fronthaul for centralized channel estimation. The RIS-side circuitry only performs baseband acquisition and forwarding, while ASFDU runs at the BS. Following the ideal-fronthaul assumption in~\cite{ma2024rdars}, the link is assumed to preserve the amplitude and phase of the received observations with sufficient transport capacity.} While working in the reflective mode, the $N_A$ active elements are interconnected via tunable admittances (marked in red and denoted by $Y_{a_1, a_2}$, $\forall a_1,a_2 \in \mathcal{A}$). In addition, $\mathbf{Y}$ is also dependent on interconnections among active and passive elements (marked in purple and denoted by $Y_{a, p}$, $\forall a \in \mathcal{A}$ and $\forall p \in \mathcal{P}$) and interconnections among passive elements (marked in green and denoted by $Y_{p_1, p_2}$, $\forall p_1, p_2 \in \mathcal{P}$). By reordering the antenna ports such that the active elements are logically grouped before the passive elements\footnote{Circuit and channel matrices use active-first ordering. Entries of their active/passive blocks are labeled by the corresponding element indices, whereas the hardware graphs use physical element order. ASFDU converts between these orderings for hardware-graph aggregation.}, $\mathbf{Y}$ can be partitioned as
\begin{equation}\label{Y}
\mathbf{Y}=\begin{bmatrix}\mathbf{Y}_{AA}&\mathbf{Y}_{AP}\\
\mathbf{Y}_{PA}&\mathbf{Y}_{PP}\end{bmatrix},
\end{equation}
where $\mathbf{Y}_{AA} \in \mathbb{C}^{N_A \times N_A}$, $\mathbf{Y}_{AP} \in \mathbb{C}^{N_A \times N_P}$, and $\mathbf{Y}_{PP} \in \mathbb{C}^{N_P \times N_P}$ characterize the interconnections among active elements, the interconnections among active and passive elements, and the interconnections among passive elements, respectively, and $\mathbf{Y}_{PA}=\mathbf{Y}_{AP}^T\in\mathbb{C}^{N_P\times N_A}$ due to the reciprocity of the network.

Specifically, if the $N_A$ active elements work in the receive mode, $\mathbf{Y}_{AA}$ can be expressed by
\begin{equation}\label{YA_receive}
[\mathbf{Y}_{AA}]_{a_1, a_2} = \begin{cases}
0, & a_1 \ne a_2, \\
Y_{\text{RF}, a_1} + \sum_{p \in \mathcal{P}} Y_{a_1, p}, & a_1 = a_2,
\end{cases}
\end{equation}
where $a_1, a_2 \in \mathcal{A}$. If the $N_A$ active elements work in the reflective mode, $\mathbf{Y}_{AA}$ can be expressed by
\begin{equation}\label{YA_reflective}
[\mathbf{Y}_{AA}]_{a_1, a_2} = \begin{cases}
-Y_{a_1, a_2}, & a_1 \ne a_2, \\
\sum_{i=1}^{N_I} Y_{a_1, i}, & a_1 = a_2,
\end{cases}
\end{equation}
where $a_1, a_2 \in \mathcal{A}$, indicating that mode switching from the receive mode to the reflective mode enables self-admittances and active-active interconnections if they exist, while the installed active-passive and passive-passive layout remains fixed.
Additionally, $\mathbf{Y}_{PP}$ and $\mathbf{Y}_{AP}$ can be respectively given by
\begin{align}
[\mathbf{Y}_{PP}]_{p_1,p_2}&=\begin{cases}
-Y_{p_1,p_2},&p_1\ne p_2,\\
\sum_{i=1}^{N_I}Y_{p_1,i},&p_1=p_2,
\end{cases}\\
[\mathbf{Y}_{AP}]_{a,p}&=-Y_{a,p},
\end{align}
where $p_1,p_2,p\in\mathcal{P}$ and $a\in\mathcal{A}$.

Alternatively, the reconfigurable network is characterized by its scattering matrix $\mathbf{\Theta}$, related to $\mathbf{Y}$ by~\cite{pozar2011microwave}
\begin{align}
\mathbf{\Theta}&=\begin{bmatrix}\mathbf{\Theta}_{AA}&\mathbf{\Theta}_{AP}\\
\mathbf{\Theta}_{PA}&\mathbf{\Theta}_{PP}\end{bmatrix},\label{Theta}\\
\mathbf{\Theta}&=(Y_0\mathbf{I}+\mathbf{Y})^{-1}(Y_0\mathbf{I}-\mathbf{Y}),\label{Theta_Y}
\end{align}
where $Y_0$ denotes the reference admittance.

The semi-passive BD-RIS-assisted MIMO channel can be modeled as an $N$-port network with $N=N_T+N_I+N_R$. OFDM represents the wideband frequency-selective propagation channel as $M$ parallel narrowband subcarrier channels, each modeled as frequency-flat. We therefore apply the multiport network analysis separately to each subcarrier channel. The propagation scattering blocks and transmit/receive voltage vectors below therefore carry the index $m\in\{1,2,\ldots,M\}$. The semi-passive BD-RIS reconfigurable network is assumed to have a frequency-flat scattering response over the operating bandwidth, with $\mathbf{\Theta}$ and its active/passive blocks common to all subcarriers. For the propagation links, $\mathbf{S}_{XY,m}$ denotes the transmission response from antenna group $Y$ to group $X$, where $T,A,P,R$ identify the BS, active RIS elements, passive RIS elements, and UE, respectively. During the multiport network analysis, we first assume the unilateral approximation to neglect propagation feedback, with the neglected blocks chosen separately for downlink and uplink transmission~\cite{nerini2024universal}. We further assume matched antennas and negligible antenna mutual coupling at the BS, BD-RIS, and UE, together with matched BS/UE source and load impedances. The underlying physical propagation channels remain reciprocal. Under these assumptions, the multiport network analysis in Appendix~\ref{App. Net. Analysis} then relates the downlink BS transmit and UE receive voltage vectors, $\mathbf{v}_{T,m}\in\mathbb{C}^{N_T\times1}$ and $\mathbf{v}_{R,m}\in\mathbb{C}^{N_R\times1}$, respectively, by
\begin{align}\label{vRvT_wideband}
\mathbf{v}_{R,m} &= \Big(\mathbf{S}_{RT,m} + \mathbf{S}_{RA,m}(\mathbf{\Theta}_{AA}\mathbf{S}_{AT,m} + \mathbf{\Theta}_{AP}\mathbf{S}_{PT,m}) \notag \\
&\quad + \mathbf{S}_{RP,m}(\mathbf{\Theta}_{PA}\mathbf{S}_{AT,m} + \mathbf{\Theta}_{PP}\mathbf{S}_{PT,m})\Big)\mathbf{v}_{T,m}.
\end{align}
Similarly, during the uplink transmission at the $m$-th subcarrier, the relationship between the voltage vector at the UE, $\mathbf{v}_{R,m}^\prime \in \mathbb{C}^{N_R \times 1}$, and the voltage vector at the BS, $\mathbf{v}_{T,m}^\prime \in \mathbb{C}^{N_T \times 1}$, is given by
\begin{align}\label{vTvR_wideband}
\mathbf{v}_{T,m}^\prime &= \Big(\mathbf{S}_{TR,m} + \mathbf{S}_{TA,m}(\mathbf{\Theta}_{AA}\mathbf{S}_{AR,m} + \mathbf{\Theta}_{AP}\mathbf{S}_{PR,m}) \notag \\
&\quad + \mathbf{S}_{TP,m}(\mathbf{\Theta}_{PA}\mathbf{S}_{AR,m} + \mathbf{\Theta}_{PP}\mathbf{S}_{PR,m})\Big)\mathbf{v}_{R,m}^\prime.
\end{align}

To adhere to standard notations in wireless communication studies and preclude any notation ambiguity with the transmitted pilot matrices $\mathbf{S}_{p1,m}^{t}$ and $\mathbf{S}_{p2,m}^{t}$ in Section \ref{Sec. Training}, we use the channel notation $\mathbf{H}_{XY,m}\triangleq\mathbf{S}_{XY,m}$, with $XY\in\{RT,AT,PT,RA,RP,TR,TA,TP,AR,PR\}$. Consequently, given (\ref{vRvT_wideband}) and (\ref{vTvR_wideband}), we can define the effective downlink channel $\mathbf{H}_m \in \mathbb{C}^{N_R \times N_T}$ and uplink channel $\mathbf{H}_m^{\mathrm{UL}}\in\mathbb{C}^{N_T\times N_R}$ for the $m$-th subcarrier as
\begin{align}
\mathbf{H}_m&\triangleq\mathbf{H}_{RT,m}
+\mathbf{H}_{RA,m}(\mathbf{\Theta}_{AA}\mathbf{H}_{AT,m}
+\mathbf{\Theta}_{AP}\mathbf{H}_{PT,m})\notag\\
&\quad+\mathbf{H}_{RP,m}(\mathbf{\Theta}_{PA}\mathbf{H}_{AT,m}
+\mathbf{\Theta}_{PP}\mathbf{H}_{PT,m}),\label{rec_H_m}\\
\mathbf{H}_m^{\mathrm{UL}}&\triangleq\mathbf{H}_{TR,m}
+\mathbf{H}_{TA,m}(\mathbf{\Theta}_{AA}\mathbf{H}_{AR,m}
+\mathbf{\Theta}_{AP}\mathbf{H}_{PR,m})\notag\\
&\quad+\mathbf{H}_{TP,m}(\mathbf{\Theta}_{PA}\mathbf{H}_{AR,m}
+\mathbf{\Theta}_{PP}\mathbf{H}_{PR,m}).\label{rec_Hu_m}
\end{align}

The complete RIS-related channels are the BS-RIS channel $\mathbf{H}_{IT,m}=[\mathbf{H}_{AT,m}^{T},\mathbf{H}_{PT,m}^{T}]^{T}$ and the RIS-UE channel $\mathbf{H}_{RI,m}=[\mathbf{H}_{RA,m},\mathbf{H}_{RP,m}]$, with active elements logically ordered before passive elements. Physical reciprocity gives $\mathbf{H}_{TI,m}=\mathbf{H}_{IT,m}^{T}$, $\mathbf{H}_{IR,m}=\mathbf{H}_{RI,m}^{T}$, and $\mathbf{H}_{TR,m}=\mathbf{H}_{RT,m}^{T}$. Together with a reciprocal BD-RIS network, $\mathbf{\Theta}=\mathbf{\Theta}^{T}$, it yields $\mathbf{H}_m=(\mathbf{H}_m^{\mathrm{UL}})^{T}$ when both directions use the same scattering matrix configuration. This reciprocity enables downlink channel acquisition through uplink pilot transmission and channel estimation.

In receive mode, the active elements acquire local pilot observations of $\mathbf{H}_{IT,m}$ and $\mathbf{H}_{IR,m}$ from the BS downlink and UE uplink pilots, respectively. Following the active-port voltage relation in \eqref{active_receive_voltage} of Appendix~\ref{App. Net. Analysis}, let $\mathbf{\Theta}^t$ represent the $t$-th scattering matrix configuration, obtained by tuning the admittance values while keeping the receive mode, installed interconnection architecture, and active-element placement fixed. We define the corresponding receive-mode operator as
\begin{equation}\label{receive_mode_operator}
\mathbf{B}^{t}=\left[\mathbf{I}_{N_A}+\mathbf{\Theta}_{AA}^t,\;
\mathbf{\Theta}_{AP}^{t}\right]\in\mathbb{C}^{N_A\times N_I},
\end{equation}
which is frequency-independent under the same assumption on the BD-RIS scattering response. The corresponding $\mathbf{B}^t$ describes the mixing of channel responses at the active elements. The following proposition establishes the required number of scattering matrix configurations for unstructured recovery of either channel using $\mathbf{B}^t$ and shows that its lower bound is attainable for the fully-connected architecture.

\begin{proposition}[Minimum number of scattering matrix configurations for unstructured local channel recovery]\label{prop:state_observability}
Consider a semi-passive BD-RIS with $1\le N_A<N_I$ active elements at arbitrary physical positions and $T$ scattering matrix configurations in receive mode represented by $\mathbf{\Theta}^t$, indexed by $t=1,\ldots,T$. Assume that the channel $\mathbf{X}_m\in\mathbb{C}^{N_I\times N_{\mathrm{tx}}}$ remains constant throughout the pilot training period. Here, $\mathbf{X}_m$ denotes either $\mathbf{H}_{IT,m}$ or $\mathbf{H}_{IR,m}$, and $N_{\mathrm{tx}}=N_T$ or $N_R$, respectively. With $\mathbf{B}^t$ defined in \eqref{receive_mode_operator}, let $\mathbf{S}_m^t$ collect the known pilots transmitted by the $N_{\mathrm{tx}}$ ports, and let $\mathbf{Y}_m^t$ collect the noiseless received samples at the $N_A$ active elements, satisfying $\mathbf{Y}_m^t=\mathbf{B}^t\mathbf{X}_m\mathbf{S}_m^t$. Suppose $\operatorname{rank}(\mathbf{S}_m^t)=N_{\mathrm{tx}}$ under every scattering matrix configuration. Without channel priors or cross-subcarrier information, unique recovery of arbitrary $\mathbf{X}_m$ is possible if and only if
\begin{equation}\label{state_observability_rank}
\overline{\mathbf{B}}_T=[(\mathbf{B}^1)^T,\ldots,(\mathbf{B}^T)^T]^T,
\quad\operatorname{rank}(\overline{\mathbf{B}}_T)=N_I.
\end{equation}
Consequently, $T\ge\lceil N_I/N_A\rceil$. For the fully-connected architecture, this bound is attainable with matched RF inputs $Y_{\mathrm{RF},a}=Y_0$ and independently tunable purely susceptive admittances that can take values arbitrarily close to zero. Under these conditions, the minimum number of scattering matrix configurations required for unstructured local channel recovery, denoted by $T_{\min}$, is
\begin{equation}\label{minimum_state_count}
T_{\min}=\left\lceil\frac{N_I}{N_A}\right\rceil.
\end{equation}
\end{proposition}

\begin{IEEEproof}
See Appendix~\ref{App. State Observability}.
\end{IEEEproof}

The required number of scattering matrix configurations depends on the BD-RIS architecture and estimation assumptions. For example, unstructured LS recovery of the reduced-coefficient cascaded channel for a reciprocal fully-connected BD-RIS requires at least $N_I(N_I+1)/2$ independent equations obtained under different scattering matrix configurations per BS-UE antenna pair after pilot separation and direct channel removal~\cite{peng2026joint}. This dimension count does not apply to methods exploiting the cascaded channel structure~\cite{wang2025lowoverhead}.

\subsection{Active-Element Placement and Interconnection Architectures}\label{Sec. Arch}

Active-element placement and receive-mode interconnections provide complementary sensing capabilities. Active elements receive local signals through their RF chains, while the scattering block $\mathbf{\Theta}_{AP}$ couples passive-element channel responses into these signals. Thus, the pilot observations at active elements contain information about both directly observed active elements and coupled passive elements. Active-element placement determines where local pilot observations are acquired across the BD-RIS aperture and how active elements are connected to passive elements within a given hardware graph. Suitable placement is therefore particularly important for achieving accurate channel estimation in sparse-connected BD-RIS architectures.

We consider uniform, centered, and edge placements at a fixed $N_A$, defined over a fixed physical element ordering before the active-first reordering. Uniform placement selects $N_A$ indices starting at Element~1 with spacing $\lfloor N_I/N_A\rfloor$; centered placement selects $N_A$ consecutive indices around the midpoint of this ordering; edge placement selects the first $N_A$ indices. These definitions apply to both uniform linear arrays (ULAs) and uniform planar arrays (UPAs). The array geometry can affect how well these placements sample spatial channel variations across the aperture. We next investigate how these placements interact with different interconnection architectures.

For interconnections, we consider four architectures: single-connected and fully-connected architectures~\cite{li2023diagonal}, followed by the sparse tridiagonal and arrowhead architectures~\cite{nerini2024diagonal}. As described in Section~\ref{Sec. Semi}, the interconnections operate differently in the two modes. Active-passive and passive-passive interconnections remain enabled in both modes, whereas active-active interconnections, when present in the installed interconnection architecture, are enabled in the reflective mode but disabled in the receive mode. We represent the receive-mode interconnection architecture as a graph with one node per RIS element and an edge between two distinct nodes if the corresponding elements are directly interconnected in the receive mode. We refer to this graph as the hardware graph. The associated binary adjacency matrix is denoted by $\mathbf{A}_{\mathrm{adj}}$. For $i\ne j$, $[\mathbf{A}_{\mathrm{adj}}]_{i,j}=1$ and $\mathbf{Y}_{i,j}\ne 0$ if elements $i$ and $j$ are directly interconnected in the receive mode, and $0$ otherwise. The diagonal entries of $\mathbf{A}_{\mathrm{adj}}$ are set to one for subsequent graph processing. Note that the hardware graph represents the direct physical interconnections between RIS elements, whereas the scattering matrix $\mathbf{\Theta}$ characterizes the resulting overall scattering response. Due to the matrix inversion in \eqref{Theta_Y}, $\mathbf{\Theta}$ can have nonzero off-diagonal entries even for pairs of elements that are not directly interconnected.

To quantify circuit complexity, we denote by $K_{cc}$ the total number of TACs installed in the reconfigurable network, irrespective of the operating mode. We use $K_{AA}^{\mathrm{rec}}$, $K_{AP}^{\mathrm{rec}}$, and $K_{PP}^{\mathrm{rec}}$ to count the enabled off-diagonal active-active, active-passive, and passive-passive interconnections in the receive mode, respectively, excluding self-admittances. Since active-active interconnections are disabled in the receive mode, $K_{AA}^{\mathrm{rec}}=0$ for all considered architectures. Table~\ref{tab:circuit_complexity} compares the considered interconnection architectures under different active-element placements. For each architecture-placement combination, it reports the total number of installed tunable admittance components ($K_{cc}$), the numbers of enabled active-active, active-passive, and passive-passive interconnections in the receive mode ($K_{AA}^{\mathrm{rec}}$, $K_{AP}^{\mathrm{rec}}$, and $K_{PP}^{\mathrm{rec}}$), and the resulting spatial sampling characteristics of the active observations. The detailed derivations of the interconnection counts and the corresponding receive-mode adjacency matrices are provided in Appendix~\ref{App. Architecture Graphs}. We next examine the four architectures in detail, focusing on how their interconnection patterns and active-element placements shape receive-mode connectivity and spatial sampling.

\begin{table*}[!t]
    \centering
    \caption{Circuit Complexity, Receive-Mode Connectivity, and Spatial Sampling Characteristics of Different Active-Element Placements and Interconnection Architectures}
    \label{tab:circuit_complexity}
    \renewcommand{\tabularxcolumn}[1]{m{#1}}
    \begin{tabularx}{\textwidth}{@{}cccccc>{\raggedright\arraybackslash}X@{}}
        \toprule
        \multirow{2}{*}{\textbf{Placement}} & \multirow{2}{*}{\textbf{Architecture}} & \multirow{2}{*}{\shortstack{\textbf{Circuit}\\\textbf{Complexity} $K_{cc}$}} & \multicolumn{3}{c}{\textbf{No. of Receive-Mode Interconnections}} & \multirow{2}{*}{\textbf{Spatial Sampling Characteristics}} \\
        \cmidrule(lr){4-6}
        & & & $K_{AA}^{\mathrm{rec}}$ & $K_{AP}^{\mathrm{rec}}$ & $K_{PP}^{\mathrm{rec}}$ & \\
        \midrule
        Arbitrary & Single-Connected & $N_I$ & $0$ & $0$ & $0$ & Independent elements; no passive-element contribution to local pilot observations \\
        \midrule
        Edge & & $2N_I-1$ & $0$ & $1$ & $N_P-1$ & One active-passive boundary; severe spatial mismatch \\
        Centered & \textbf{Tridiagonal (Sparse)} & $2N_I-1$ & $0$ & $2$ & $N_P-2$ & Two active-passive boundaries; sampling on both sides \\
        Uniform & & $2N_I-1$ & $0$ & $2N_A-1$ & $N_I-2N_A$ & Every active element connected to passive elements; distributed observations \\
        \midrule
        Edge & & $2N_I-1$ & $0$ & $N_P$ & $0$ & Only one active element connected to passive elements; severe spatial mismatch \\
        Centered & Arrowhead (Sparse) & $2N_I-1$ & $0$ & $N_A$ & $N_P-1$ & Every active element connected to passive elements; clustered observations \\
        Uniform & & $2N_I-1$ & $0$ & $N_P$ & $0$ & Only one active element connected to passive elements; distributed observations \\
        \midrule
        All three & Fully-Connected & $\frac{N_I(N_I+1)}{2}$ & $0$ & $N_AN_P$ & $\frac{N_P(N_P-1)}{2}$ & Every active-passive pair connected; placement-dependent spatial sampling \\
        \bottomrule
    \end{tabularx}
\end{table*}

\subsubsection{Single-Connected Architecture}
Each RIS element has an independent self-admittance, making $\mathbf{Y}$ diagonal with $\mathbf{Y}_{AP}=\mathbf{Y}_{PA}=\mathbf{0}$. It follows from \eqref{Theta_Y} that $\mathbf{\Theta}_{AP}=\mathbf{0}$, so passive-element channel responses do not contribute to pilot observations at active elements through BD-RIS scattering. Their recovery therefore relies on channel priors relating the channel responses at observed and unobserved elements.

\subsubsection{Fully-Connected Architecture}
The fully-connected architecture directly interconnects every pair of distinct RIS elements. In receive mode, active-active interconnections are disabled, whereas all active-passive and passive-passive interconnections remain enabled. Consequently, every passive element remains directly interconnected with every active element, providing the maximum possible active-passive connectivity. For this architecture, circuit complexity grows quadratically with $N_I$.

Uniform, centered, and edge placements have identical circuit complexity and receive-mode interconnection counts. They nevertheless produce different spatial distributions of active-element observations. Uniform placement distributes the observations across the aperture, whereas centered and edge placements concentrate them near the array center and one end, respectively. This affects how well the active-element observations represent channel variations across the aperture.

\subsubsection{Sparse-Connected Architectures}
The tridiagonal and arrowhead architectures have the same circuit complexity, which grows linearly with $N_I$. Unlike the fully-connected architecture, their receive-mode interconnection patterns depend on active-element placement.

\paragraph{Tridiagonal architecture}
Direct interconnections between adjacent RIS elements form a chain.
\begin{itemize}
\item \textbf{Tridiagonal-Edge:} Only the active element at the boundary remains directly interconnected with the passive chain. The active-element observations are therefore concentrated at one end of the aperture, leaving distant passive elements without nearby active observations.
\item \textbf{Tridiagonal-Centered:} The active block is flanked by two passive subarrays. The two active-passive boundary interconnections allow passive-element channel responses from both sides of the active block to contribute to local pilot observations.
\item \textbf{Tridiagonal-Uniform:} The distributed active-element placement leaves the full chain connected in receive mode. Active observations provide nearby spatial samples for passive elements, supporting channel recovery through local spatial correlations.
\end{itemize}

\paragraph{Arrowhead architecture}
Element~1 is directly interconnected with every other element, while no direct interconnections exist among the remaining elements.
\begin{itemize}
\item \textbf{Arrowhead-Edge:} Element~1 is active and is the only active element directly interconnected with passive elements. Since the active elements are clustered at one end of the aperture, their pilot observations are also spatially concentrated there.
\item \textbf{Arrowhead-Centered:} Element~1 is passive and serves as a hub directly interconnected with every active element. This provides a shared coupling route through which passive-element channel responses can contribute to the pilot observations at all active elements, which are clustered near the aperture center.
\item \textbf{Arrowhead-Uniform:} Element~1 remains the only active element directly interconnected with passive elements, giving the same receive-mode interconnection counts as edge placement. However, the active-element observations are distributed across the aperture, providing broader spatial sampling and reducing spatial mismatch.
\end{itemize}

These placement and architecture comparisons identify two complementary design principles. Spatial matching depends on whether the pilot observations at active elements represent channel variations across the aperture. Receive-mode connectivity controls the scattering coupling of passive-element channel responses into local pilot observations. Both the number of enabled active-passive interconnections and their distribution across active elements matter. Their relative importance depends on the channel correlations and the estimator. Section~\ref{Sec. Sim.} evaluates these effects for the BS-RIS and RIS-UE channels. Among these architecture-placement pairs, the tridiagonal architecture with uniform placement combines distributed sampling with sparse active-passive interconnections, providing an efficient balance between spatial sampling, receive-mode connectivity, and circuit complexity.

\begin{remark}[Interconnection Architectures for Channel Estimation and Data Transmission]\label{rem:interconnection_architecture}
Existing BD-RIS interconnection architectures have primarily been designed to maximize data transmission performance while minimizing circuit complexity\cite{nerini2024diagonal,wu2025beyonddiagonal,zhou2026beyonddiagonal}. For instance, tridiagonal and arrowhead architectures are two tree-connected architectures that achieve the received signal power upper bound in MISO systems with perfect CSI~\cite{nerini2024diagonal}. However, for semi-passive BD-RIS channel estimation, the main design consideration is how the interconnection architecture interacts with active-element placement to enable informative pilot observations of passive-element channel responses. Consequently, architectures with identical circuit complexity can exhibit substantially different channel estimation performance.

In this work, the active-passive and passive-passive interconnections remain enabled in both operating modes, while the active-active interconnections, if present, are enabled only in the reflective mode. More generally, additional switches could allow different interconnection architectures to be employed for channel estimation and data transmission. The joint design of mode-dependent interconnection architectures to balance channel estimation accuracy, data transmission performance, and circuit complexity is left for future work.
\end{remark}

\subsection{Signal Model}
During the downlink data transmission phase, the active elements of the semi-passive BD-RIS operate in the reflective mode. The received signal at the UE on subcarrier $m$, denoted as $\mathbf{y}_m \in \mathbb{C}^{N_R \times 1}$, is modeled as
\begin{align}\label{data_transmission}
&\mathbf{y}_m = \mathbf{H}_m \mathbf{P}_m \mathbf{x}_m + \mathbf{n}_m,
\end{align}
where $\mathbf{P}_m \in \mathbb{C}^{N_T \times N_s}$ represents the downlink precoding matrix for $N_s$ data streams, $\mathbf{x}_m \in \mathbb{C}^{N_s \times 1}$ is the transmitted data symbol vector, and $\mathbf{n}_m \sim \mathcal{CN}(\mathbf{0}, \sigma^2 \mathbf{I}_{N_R})$ is the additive white Gaussian noise (AWGN) on subcarrier $m$.

To optimize the downlink precoding matrix $\mathbf{P}_m$, the downlink channel $\mathbf{H}_m$ needs to be accurately estimated.

\subsection{Training Overhead}\label{Sec. Overhead}

Acquiring the CSI required for precoding consumes time-frequency resources that could otherwise carry data. We measure this training overhead by the number of occupied pilot REs and total training duration. Each RE spans one subcarrier and one OFDM symbol, as defined in 3GPP New Radio (NR) Technical Specification (TS)~$38.211$~\cite{3gpp2023ts38211}. A training block is the time interval for pilot training under one scattering matrix configuration, during which the scattering matrix $\mathbf{\Theta}$ remains fixed.

Each training block consists of downlink pilot training, a guard period (GP), and uplink pilot training in sequence. A pilot training period comprises $T$ training blocks with distinct scattering matrices $\mathbf{\Theta}^1,\ldots,\mathbf{\Theta}^T$, while the component channels are assumed approximately constant over the pilot training period. Let $N_{\text{symb}}^{\text{DL}}$, $N_{\text{symb}}^{\text{UL}}$, and $N_{\text{symb}}^{\text{GP}}$ denote the number of OFDM symbols allocated for downlink pilot training, uplink pilot training, and the GP within each training block, respectively.\footnote{NR time-division duplexing (TDD) distinguishes downlink (D), uplink (U), and flexible (F) symbols. Flexible symbols left unused between downlink and uplink transmissions can provide a GP for propagation delays and transmitter/receiver switching. Their allocation follows 3GPP TS $38.213$, Clause~$11.1$ \cite{3gpp2023ts38213}, where the GP length can be configured flexibly.} Let $M_{\text{pilot}}^{\text{DL}}$ and $M_{\text{pilot}}^{\text{UL}}$ denote the numbers of occupied pilot subcarriers per downlink and uplink pilot symbol, respectively. For fixed counts across training blocks, the total training duration in OFDM symbol durations and occupied pilot RE count are
\begin{align}
\tau_{\text{total}}&=T(N_{\text{symb}}^{\text{DL}}+N_{\text{symb}}^{\text{GP}}+N_{\text{symb}}^{\text{UL}}),\label{tau_total}\\
N_{\mathrm{RE}}&=T(N_{\text{symb}}^{\text{DL}}M_{\text{pilot}}^{\text{DL}}+N_{\text{symb}}^{\text{UL}}M_{\text{pilot}}^{\text{UL}}).\label{pilot_RE_overhead}
\end{align}
The GP contributes to elapsed time but carries no pilots.

\eqref{pilot_RE_overhead} shows that pilot RE occupancy scales multiplicatively with the number of allocated symbols ($N_{\text{symb}}^{\text{DL}}$ and $N_{\text{symb}}^{\text{UL}}$) and occupied subcarriers ($M_{\text{pilot}}^{\text{DL}}$ and $M_{\text{pilot}}^{\text{UL}}$) per training block, as well as the number of scattering matrix configurations $T$. Our framework reduces training overhead along all three dimensions. \textit{First}, during each training block, the $N_A$ active elements receive downlink pilots from the BS and uplink pilots from the UE during their respective training phases, observing the BS-RIS and RIS-UE channels, respectively. Each occupied pilot RE thus yields $N_A$ local receive outputs, which also contain passive-element channel responses coupled through the interconnections. These multiple spatial channel observations per training block enable separate link recovery with a smaller number of scattering matrix configurations $T$, as quantified under full-row-rank per-subcarrier pilots in Proposition~\ref{prop:state_observability}. \textit{Second}, sparse comb allocation reduces the occupied subcarrier counts $M_{\text{pilot}}^{\text{DL}}$ and $M_{\text{pilot}}^{\text{UL}}$. \textit{Third}, the spatial-frequency interleaved pilot scheme requires only one downlink and one uplink OFDM pilot symbol per training block, i.e., $N_{\text{symb}}^{\text{DL}}=N_{\text{symb}}^{\text{UL}}=1$. The training overhead thus becomes
\begin{equation}\label{interleaved_training_overhead}
\begin{aligned}
N_{\mathrm{RE}} &= T \big(M_{\text{pilot}}^{\text{DL}} + M_{\text{pilot}}^{\text{UL}}\big),\\
\tau_{\text{total}} &= T \big(2+N_{\text{symb}}^{\text{GP}}\big).
\end{aligned}
\end{equation}
In the following section, we propose the pilot training protocol and spatial-frequency interleaved pilot scheme that realize the reduced occupied subcarrier counts and symbol counts.

\section{Pilot Training Protocol and Spatial-Frequency Interleaved Pilot Scheme}\label{Sec. Training}

To ensure the practical applicability of the proposed channel estimation framework, we align our training protocol and pilot scheme designs with 3GPP NR TS $38.211$~\cite{3gpp2023ts38211}. Below, we introduce our pilot training protocol and spatial-frequency interleaved pilot scheme on the NR resource grid, respectively.

\subsection{Pilot Training Protocol}\label{Sec. Protocol}
Following the training block structure defined in Section~\ref{Sec. Overhead}, we first sample the permitted branch and passive self-admittance susceptances and assemble reciprocal receive-mode admittance matrices $\mathbf{Y}^t$, with the interconnection architecture and RF loads fixed. The scattering matrices are then computed using \eqref{Theta_Y} and collected into the set of scattering matrices $\mathcal{Q}=\{\mathbf{\Theta}^{t}\mid t=1,\ldots,T\}$.

Downlink pilot training is conducted via pilot transmissions from the BS and reception at the active elements of the semi-passive BD-RIS. Specifically, at the $t$-th training block, $t \in \{1,2,\ldots,T\}$, the BS transmits the downlink pilot matrix $\mathbf{S}_{p1,m}^t \in \mathbb{C}^{N_T \times N_{\text{symb}}^{\text{DL}}}$ on subcarrier $m$. Following \eqref{active_receive_voltage} in Appendix~\ref{App. Net. Analysis} and \eqref{receive_mode_operator}, the corresponding received signal at the active elements of the semi-passive BD-RIS, i.e., $\mathbf{Y}_{p1, m}^t \in \mathbb{C}^{N_A \times N_{\text{symb}}^{\text{DL}}}$, can be expressed as
\begin{equation}\label{downlink_pilot_RIS}
\mathbf{Y}_{p1, m}^t = \mathbf{B}^t\mathbf{H}_{IT,m}\mathbf{S}_{p1,m}^t + \mathbf{N}_{p1, m}^t,
\end{equation}
where $\mathbf{N}_{p1, m}^t\in\mathbb{C}^{N_A\times N_{\text{symb}}^{\text{DL}}}$ denotes the AWGN matrix over the downlink pilot symbols.

In contrast, by leveraging uplink-downlink channel reciprocity, uplink pilot training is conducted via pilot transmissions from the UE and reception at the active elements of the semi-passive BD-RIS and the antennas at the BS simultaneously. Denoting the uplink pilot matrix on subcarrier $m$ over the $t$-th training block as $\mathbf{S}_{p2,m}^t \in \mathbb{C}^{N_R \times N_{\text{symb}}^{\text{UL}}}$, the corresponding received signals at the BD-RIS active elements ($\mathbf{Y}_{p2\text{-RIS}, m}^t \in \mathbb{C}^{N_A \times N_{\text{symb}}^{\text{UL}}}$) and the BS antennas ($\mathbf{Y}_{p2\text{-BS}, m}^t \in \mathbb{C}^{N_T \times N_{\text{symb}}^{\text{UL}}}$), following \eqref{active_receive_voltage_uplink} in Appendix~\ref{App. Net. Analysis} and \eqref{vTvR_wideband}, are expressed respectively as
\begin{align}
\mathbf{Y}_{p2\text{-RIS}, m}^t &= \mathbf{B}^t\mathbf{H}_{IR,m}\mathbf{S}_{p2,m}^t + \mathbf{N}_{p2\text{-RIS}, m}^t, \label{uplink_pilot_RIS} \\
\mathbf{Y}_{p2\text{-BS}, m}^t &= \mathbf{H}_m^{\mathrm{UL},t} \mathbf{S}_{p2,m}^t + \mathbf{N}_{p2\text{-BS}, m}^t, \label{uplink_pilot_BS}
\end{align}
where $\mathbf{H}_m^{\mathrm{UL},t} \in \mathbb{C}^{N_T \times N_R}$ is the effective uplink channel for the scattering matrix configuration represented by $\mathbf{\Theta}^t$, and $\mathbf{N}_{p2\text{-RIS}, m}^t$ and $\mathbf{N}_{p2\text{-BS}, m}^t$ denote the AWGN matrices over the corresponding pilot symbols.

Having established the pilot training protocol, the next critical challenge is the design of instantaneous pilot signals within $N_{\text{symb}}^{\text{DL}}$ and $N_{\text{symb}}^{\text{UL}}$ symbol durations across $M$ subcarriers, i.e., $\mathbf{S}_{p1,m}^t \in \mathbb{C}^{N_T \times N_{\text{symb}}^{\text{DL}}},\mathbf{S}_{p2,m}^t \in \mathbb{C}^{N_R \times N_{\text{symb}}^{\text{UL}}}$, $m \in \{1,2,\ldots,M\}$, $t \in \{1,2,\ldots,T\}$, to circumvent prohibitive pilot overhead.

\subsection{Spatial-Frequency Interleaved Pilot Scheme}\label{Sec. Pilot}

In 3GPP NR, pilot training for multiple transmit antennas can require multiple OFDM symbols to distinguish their channel responses, particularly for large arrays. Repeating such multi-symbol pilot training across BD-RIS scattering matrix configurations increases pilot RE occupancy and can consume a substantial fraction of the coherence block. Therefore, we propose the spatial-frequency interleaved pilot scheme structured upon the standard channel state information reference signal (CSI-RS) and sounding reference signal (SRS) designs in 3GPP TS $38.211$~\cite{3gpp2023ts38211}, reducing the required pilot duration to one downlink and one uplink OFDM symbol per training block.

\subsubsection{Downlink Pilot Design} In standard multiport CSI-RS configurations, code domain multiplexing (CDM) is used to multiplex transmit antenna ports. While some CDM mappings for $2$ or $4$ antenna ports fit within a single OFDM symbol (e.g., fd-CDM2), the CDM mappings for large antenna arrays occupy multiple OFDM symbols (e.g., cdm4-FD2-TD2 and cdm8-FD2-TD4 for $32$ ports)~\cite{3gpp2023ts38211}. For the downlink pilot training phase, the standard CSI-RS symbols are modulated using a binary pseudo-random sequence $c$, which is deterministically governed by a length-$31$ Gold pseudo-random sequence generator. On the NR resource grid, each resource block (RB) contains $12$ consecutive subcarriers. Let $\rho_{\mathrm{eq}}$ denote the downlink pilot density, measured in occupied pilot REs per RB per pilot symbol,\footnote{According to 3GPP TS $38.211$, the frequency-domain allocation of reference signals is specified using distinct metrics: the CSI-RS utilizes ``pilot density'' (formally defined as the exact number of resource elements allocated per resource block per antenna port), while the SRS employs a ``comb size'' (indicating the uniform subcarrier interval between adjacent allocated resource elements).} such that pilots are mapped over $M_{\text{pilot}}^{\text{DL}} = \lfloor M \times (\rho_{\text{eq}}/12) \rfloor$ subcarriers and the binary pseudo-random sequence $c$ thus has a length of $2M_{\text{pilot}}^{\text{DL}}$. Its samples are numbered from one, with $c(1)$ denoting the first output of the standard Gold-sequence generator. Defining the pilot sequence index $k \in \{1,2,\ldots,M_{\text{pilot}}^{\text{DL}}\}$, the mapped subcarrier index is explicitly determined as $m = 1+(k-1)(12/\rho_{\text{eq}}) + \Delta_{\text{DL}}^{(t)}$, where $\Delta_{\text{DL}}^{(t)}$ denotes the time-varying downlink subcarrier offset. To vary the frequency sampling locations across successive observations for better sampling, this offset is shifted with the training block index $t$ as $\Delta_{\text{DL}}^{(t)} = \big(\Delta_{\text{DL}} + (t-1)\big) \bmod (12/\rho_{\text{eq}})$, with $\Delta_{\text{DL}}$ being the initial base offset.

For training block $t$, only antenna $n=n_{k,t}$ transmits on the $k$-th allocated downlink subcarrier, with pilot value
\begin{equation}\label{csi_rs_interleaved}
\begin{aligned}
\relax [\mathbf{S}_{p1,m}^t]_{n,1}
&=\sqrt{P_{\mathrm{DL}}/2}\,\big[(1-2c(2k-1))\\
&\qquad+\mathrm{j}(1-2c(2k))\big],
\end{aligned}
\end{equation}
where $P_{\mathrm{DL}}$ is the normalized squared magnitude of a nonzero downlink pilot symbol and $n\in\{1,2,\ldots,N_T\}$ denotes the BS transmit antenna index and identifies the pilot matrix row. All other entries are zero. The scheduled antenna index $n_{k,t}$ is dynamically block-shifted across successive training blocks via
\begin{equation}\label{dl_antenna_shift}
n_{k,t} = 1+\big(k-1 + (t-1)M_{\text{pilot}}^{\text{DL}}\big)\bmod N_T.
\end{equation}
According to \eqref{csi_rs_interleaved} and \eqref{dl_antenna_shift}, one symbol excites $\min(M_{\text{pilot}}^{\text{DL}},N_T)$ distinct BS antenna ports across its allocated subcarriers. If full transmit-port coverage were required within one training block, continuing the block-shifted interleaving over its pilot symbols would require $N_{\mathrm{symb}}^{\mathrm{DL}}\ge\lceil N_T/M_{\mathrm{pilot}}^{\mathrm{DL}}\rceil$, as established in Proposition~\ref{prop:overhead_bound}.

\subsubsection{Uplink Pilot Design} For the uplink pilot training phase, the standard SRS utilizes a Zadoff-Chu (ZC) base sequence at the UE. To map onto the allocated resource grid, the base ZC sequence, denoted as $r_{\text{ZC}}$, is generated with a prime length $N_{\text{ZC}}$ and is subsequently cyclically extended to match the total pilot length $M_{\text{pilot}}^{\text{UL}}$. The extended sequence is indexed by $q=1,\ldots,M_{\text{pilot}}^{\text{UL}}$, with $r_{\text{ZC}}(1)$ denoting its first sample.\footnote{$N_{\text{ZC}}$ is defined by 3GPP TS $38.211$ as the largest prime number strictly satisfying $N_{\text{ZC}} < M_{\text{pilot}}^{\text{UL}}$.} Let $K_{\text{comb}}^{\text{UL}}$ and $\Delta_{\text{UL}}$ denote the uplink subcarrier comb size and the initial base offset, respectively. Similar to the downlink pilot training phase, given a pilot sequence with length $M_{\text{pilot}}^{\text{UL}} = \lfloor M/K_{\text{comb}}^{\text{UL}} \rfloor$ and pilot sequence index $q \in \{1,2,\ldots,M_{\text{pilot}}^{\text{UL}}\}$, the mapped subcarrier index is explicitly determined as $m = 1+(q-1)K_{\text{comb}}^{\text{UL}} + \Delta_{\text{UL}}^{(t)}$, where $\Delta_{\text{UL}}^{(t)}$ denotes the time-varying uplink subcarrier offset. The uplink offset similarly varies the frequency sampling locations across successive training blocks according to $\Delta_{\text{UL}}^{(t)} = \big(\Delta_{\text{UL}} + (t-1)\big) \bmod K_{\text{comb}}^{\text{UL}}$.

For training block $t$, only antenna $e=e_{q,t}$ transmits on the $q$-th allocated uplink subcarrier, with pilot value
\begin{equation}\label{srs_interleaved}
\begin{aligned}
\relax [\mathbf{S}_{p2,m}^t]_{e,1}
&=\sqrt{P_{\mathrm{UL}}}\,r_{\text{ZC}}(q)\\
&\quad\times\exp\!\left(\mathrm{j}\frac{2\pi(e_{q,t}-1)(q-1)}{N_R}\right),
\end{aligned}
\end{equation}
where $P_{\mathrm{UL}}$ is the normalized squared magnitude of a nonzero uplink pilot symbol and $e\in\{1,2,\ldots,N_R\}$ denotes the UE transmit antenna index and identifies the pilot matrix row. All other entries are zero. The scheduled antenna index $e_{q,t}$ is dynamically block-shifted across successive training blocks via
\begin{equation}\label{ul_antenna_shift}
e_{q,t} = 1+\big(q-1 + (t-1)M_{\text{pilot}}^{\text{UL}}\big)\bmod N_R.
\end{equation}

As with the downlink design, one uplink symbol excites $\min(M_{\text{pilot}}^{\text{UL}},N_R)$ UE ports, and full port coverage within a training block requires $N_{\mathrm{symb}}^{\mathrm{UL}}\ge\lceil N_R/M_{\mathrm{pilot}}^{\mathrm{UL}}\rceil$ according to Proposition~\ref{prop:overhead_bound}.

To briefly summarize, the proposed sparse frequency-domain allocation, with specifically only $M_{\text{pilot}}^{\text{DL}}$/ $M_{\text{pilot}}^{\text{UL}}$ pilot-occupied subcarriers for downlink and uplink, respectively, and $N_{\text{symb}}^{\text{DL}}=N_{\text{symb}}^{\text{UL}}=1$, reduces the pilot RE overhead multiplied across the $T$ scattering matrix configurations and realizes the reduced pilot overhead listed in \eqref{interleaved_training_overhead}. 

\begin{proposition}[Minimum symbol count for transmit-port coverage]\label{prop:overhead_bound}
For an array with $N_{\mathrm{tx}}$ transmit ports and $L_p$ allocated pilot subcarriers per symbol, continuing the block-shifted interleaving with stride $L_p$ covers all ports in a minimum of $\lceil N_{\mathrm{tx}}/L_p\rceil$ consecutive symbols. If full port coverage is required within each training block, the corresponding bounds are $N_{\mathrm{symb}}^{\mathrm{DL}}\ge\lceil N_T/M_{\mathrm{pilot}}^{\mathrm{DL}}\rceil$ for downlink pilot training and $N_{\mathrm{symb}}^{\mathrm{UL}}\ge\lceil N_R/M_{\mathrm{pilot}}^{\mathrm{UL}}\rceil$ for single-user uplink pilot training. These bounds ensure that each transmit port is excited at least once across the allocated pilot resources, but do not guarantee complete transmit-port coverage at each individual subcarrier.
\end{proposition}

\begin{IEEEproof}
See Appendix~\ref{App. Port Coverage}.
\end{IEEEproof}

The proposed pilot scheme assigns each occupied pilot RE to one transmit port, providing directly separated spatial-frequency anchors with reduced reliance on code domain demultiplexing. The block-shifted port allocation, downlink frequency offsets $\Delta_{\mathrm{DL}}^{(t)}$, and uplink comb offsets $\Delta_{\mathrm{UL}}^{(t)}$ provide complementary spatial-frequency samples across successive training blocks. Nevertheless, even if all BS or UE ports are excited across the allocated pilot subcarriers, their responses are not observed at every subcarrier within a training block. Whether the observations from different training blocks together permit unique recovery must therefore be assessed jointly through the receive-mode operators and pilot matrices.

Proposition~\ref{prop:state_observability} assumes that each pilot matrix $\mathbf{S}_m^t\in\mathbb{C}^{N_{\mathrm{tx}}\times N_{\mathrm{symb}}}$ has full row rank $N_{\mathrm{tx}}$, where $N_{\mathrm{symb}}=N_{\mathrm{symb}}^{\mathrm{DL}}$ or $N_{\mathrm{symb}}^{\mathrm{UL}}$ for downlink or uplink pilot training, respectively. Our single-symbol allocation gives $\operatorname{rank}(\mathbf{S}_m^t)\le1$ and cannot satisfy this assumption when $N_{\mathrm{tx}}>1$. Using the same branch notation, vectorizing the receive-mode observation model in \eqref{downlink_pilot_RIS} or \eqref{uplink_pilot_RIS} and stacking the resulting equations for $\mathbf{\Theta}^1,\ldots,\mathbf{\Theta}^T$ gives the joint sensing matrix for the pilots and scattering matrix configurations
\begin{equation}\label{joint_pilot_state_operator}
\mathcal{M}_m=
\begin{bmatrix}
(\mathbf{S}_m^1)^T\otimes\mathbf{B}^1\\
\vdots\\
(\mathbf{S}_m^T)^T\otimes\mathbf{B}^T
\end{bmatrix}\in\mathbb{C}^{TN_A N_{\mathrm{symb}}\times N_I N_{\mathrm{tx}}}.
\end{equation}
This matrix maps the $N_I N_{\mathrm{tx}}$ entries of $\operatorname{vec}(\mathbf{X}_m)$ to the $TN_A N_{\mathrm{symb}}$ noiseless samples at active elements stacked across scattering matrix configurations. Unique unstructured recovery at each subcarrier therefore requires full column rank, $\operatorname{rank}(\mathcal{M}_m)=N_I N_{\mathrm{tx}}$, and hence at least $TN_A N_{\mathrm{symb}}\ge N_I N_{\mathrm{tx}}$. Full row rank of $\mathbf{S}_m^t$ separates transmit-port responses, whereas full column rank of $\mathcal{M}_m$ determines all channel coefficients. With $N_{\mathrm{symb}}=1$, the bound $TN_A\ge N_I$ does not ensure enough linearly independent observation equations for every transmit-port response at each subcarrier. ASFDU in Section~\ref{Sec. Framework} therefore combines physical residual corrections based on the known receive-mode operators $\mathbf{B}^t$ and pilot matrices $\mathbf{S}_m^t$ with learned spatial-frequency channel priors to recover the full channel matrices from these observations. The physical residual corrections fit the received observations under the actual active-passive scattering coupling and sparse pilot excitation, while the learned priors infer coefficients not uniquely determined by these observations.

\section{Architecture-Aware Spatial-Frequency Deep Unfolding for Channel Estimation}\label{Sec. Framework}

We now present ASFDU to recover the individual channels from the pilot observations in Section~\ref{Sec. Training}. Its unfolded layers apply physical residual corrections and learned spatial-frequency refinements, with the receive-mode adjacency matrix $\mathbf{A}_{\mathrm{adj}}$ defined in Section~\ref{Sec. Arch} guiding graph-based spatial feature aggregation.  Specifically, ASFDU operates in three stages: 1) measurement-based initial prior generation for the BS-RIS and UE-RIS channels, 2) physical residual correction and spatial-frequency refinement through unfolded layers, and 3) direct UE-BS channel refinement after reconstructing and subtracting the estimated cascaded channel contribution. The two RIS-related channel estimation branches have separate parameters and share the same update structure.

\subsection{Measurement-Based Initial Prior Generation}

ASFDU constructs its initial priors from the pilot observations received at the active elements. The downlink pair $(\mathbf{Y}_{p1,m}^{t},\mathbf{S}_{p1,m}^{t})$ initializes the BS-RIS channel estimation branch, whereas the uplink pair $(\mathbf{Y}_{p2\text{-RIS},m}^{t},\mathbf{S}_{p2,m}^{t})$ initializes the UE-RIS channel estimation branch. The BS observation $\mathbf{Y}_{p2\text{-BS},m}^{t}$ is reserved for direct channel refinement. Since the two RIS-related channel estimation branches follow the same procedure, we suppress the pilot-phase labels $p1$ and $p2$ and let $N_{\mathrm{tx}}$ equal $N_T$ or $N_R$, respectively. The target $\mathbf{X}_m^\star\in\mathbb{C}^{N_I\times N_{\mathrm{tx}}}$ denotes $\mathbf{H}_{IT,m}$ or $\mathbf{H}_{IR,m}$, with its rows ordered as active elements followed by passive elements.

The receive-mode observation models \eqref{downlink_pilot_RIS} and \eqref{uplink_pilot_RIS} can therefore be written in the common form
\begin{equation}\label{asfdu_local_observation}
\mathbf{Y}_m^{t}=\mathbf{B}^{t}\mathbf{X}_m^\star\mathbf{S}_m^{t}
+\mathbf{N}_m^{t}.
\end{equation}

Concatenating the observations and pilots collected under the $T$ scattering matrix configurations and applying the pilot pseudoinverse gives the initialization features
\begin{align}
\mathbf{Y}_m&=[\mathbf{Y}_m^{1},\ldots,\mathbf{Y}_m^{T}],\quad
\mathbf{S}_m=[\mathbf{S}_m^{1},\ldots,\mathbf{S}_m^{T}],\label{asfdu_stacked_pilots}\\
\mathbf{V}_m&=\mathbf{Y}_m\mathbf{S}_m^\dagger\in\mathbb{C}^{N_A\times N_{\mathrm{tx}}},\label{asfdu_initial_features}
\end{align}
where $\mathbf{S}_m^\dagger$ is the Moore-Penrose pseudoinverse.

The projected features are prepared differently for the two branches. The BS-RIS channel estimation branch retains zeros at unobserved subcarrier-port positions, whereas the UE-RIS channel estimation branch linearly interpolates each transmit port's projected features along the frequency dimension. Let $\mathbf{V}_m^{\mathrm{in}}$ denote the resulting feature at subcarrier $m$ and $\underline{\mathbf{V}}^{\mathrm{in}}=[\mathbf{V}_1^{\mathrm{in}},\ldots,\mathbf{V}_{M}^{\mathrm{in}}]\in\mathbb{C}^{N_A\times N_{\mathrm{tx}}\times M}$ denote the feature tensor formed by stacking subcarrier slices along the third dimension. Interpolated entries serve as initialization features.

A frequency convolutional mixer and a multilayer perceptron (MLP) map these features to an initial prior for the physical active-element channel rows. Let $\mathcal{R}:\mathbb{C}^{N_A\times N_{\mathrm{tx}}}\to\mathbb{R}^{F_0}$, with $F_0=2N_AN_{\mathrm{tx}}$, stack the real and imaginary entries in element-port order, and let $\mathcal{R}^{-1}$ restore their complex matrix form. With root-mean-square (RMS) normalization, the mapping is
\begin{equation}\label{asfdu_learned_initial_prior}
\mathbf{X}_{\mathrm{act},m}^{(0)}
=\gamma_{\mathrm{rms}}\mathcal{R}^{-1}\!\left[
\mathcal{F}_{\mathrm{MLP}}\!\left(
\sum_{i=-d}^{d}\mathbf{W}_{\mathrm{conv}}^{(i)}
\frac{\mathcal{R}(\mathbf{V}_{m+i}^{\mathrm{in}})}{\gamma_{\mathrm{rms}}}
\right)\right],
\end{equation}
where $\gamma_{\mathrm{rms}}$ is the RMS scale of $\underline{\mathbf{V}}^{\mathrm{in}}$, $\mathbf{W}_{\mathrm{conv}}^{(i)}\in\mathbb{R}^{F_0\times F_0}$ are the convolutional weights with a receptive field of $2d+1$, and $\mathcal{F}_{\mathrm{MLP}}:\mathbb{R}^{F_0}\to\mathbb{R}^{F_0}$ is a nonlinear feature mapper. Zero padding is used when $m+i$ lies outside $\{1,\ldots,M\}$, where $i$ denotes a signed convolution shift. This yields the learned prior that is subsequently refined using the receive-mode observation model in \eqref{asfdu_local_observation}. The passive rows are initialized as $\mathbf{X}_{\mathrm{pas},m}^{(0)}=\mathbf{0}\in\mathbb{C}^{N_P\times N_{\mathrm{tx}}}$, giving the initial channel estimate $\mathbf{X}_m^{(0)}\in\mathbb{C}^{N_I\times N_{\mathrm{tx}}}$ as
\begin{equation}
\mathbf{X}_m^{(0)}=[(\mathbf{X}_{\mathrm{act},m}^{(0)})^T,
(\mathbf{X}_{\mathrm{pas},m}^{(0)})^T]^T.
\end{equation}

\subsection{Physical Residual Correction and Spatial-Frequency Refinement}\label{Sub. Sec. Joint Rolling}
For each subcarrier, define the physical data-fidelity function
\begin{equation}\label{asfdu_data_fidelity}
f_m(\mathbf{X})=\frac{1}{2}\sum_{t=1}^{T}\|\mathbf{Y}_m^{t}-\mathbf{B}^{t}\mathbf{X}\mathbf{S}_m^{t}\|_F^2.
\end{equation}
ASFDU refines $\mathbf{X}_m^{(0)}$ through $L$ unfolded layers. At layer $l\in\{1,\ldots,L\}$, the residual is evaluated for each scattering matrix configuration represented by $\mathbf{\Theta}^t$
\begin{equation}\label{asfdu_state_residual}
\mathbf{R}_m^{t,(l)}=\mathbf{Y}_m^{t}
-\mathbf{B}^{t}\mathbf{X}_m^{(l-1)}\mathbf{S}_m^{t}.
\end{equation}
The negative Euclidean gradient of $f_m$ at the current estimate is $\sum_{t=1}^{T}(\mathbf{B}^{t})^H\mathbf{R}_m^{t,(l)}(\mathbf{S}_m^{t})^H$, treating real and imaginary parts as real coordinates. Equivalently, this is $\mathcal{M}_m^H$ in \eqref{joint_pilot_state_operator} applied to the vectorized residuals stacked across scattering matrix configurations and reshaped as a matrix. ASFDU computes it using $\mathbf{B}^t$ and $\mathbf{S}_m^t$ without explicitly constructing $\mathcal{M}_m$. To account for pilot power and correlations between pilot sequences, we multiply this negative-gradient matrix on the right by the regularized pseudoinverse $(\mathbf{C}_m+\epsilon\mathbf{I}_{N_{\mathrm{tx}}})^\dagger$ of the pilot Gram matrix $\mathbf{C}_m$ and scale it by $1/N_A$. The resulting direction and pilot Gram matrix are
\begin{align}
\mathbf{G}_m^{(l)}&=N_A^{-1}\left[\sum_{t=1}^{T}(\mathbf{B}^{t})^H
\mathbf{R}_m^{t,(l)}(\mathbf{S}_m^{t})^H\right]\notag\\
&\quad\times(\mathbf{C}_m+\epsilon\mathbf{I}_{N_{\mathrm{tx}}})^\dagger,\label{asfdu_physical_update}\\
\mathbf{C}_m&=\sum_{t=1}^{T}\mathbf{S}_m^{t}(\mathbf{S}_m^{t})^H
=\mathbf{S}_m\mathbf{S}_m^H,\label{asfdu_pilot_gram}
\end{align}
where $\epsilon=10^{-9}$.
The diagonal entries of $\mathbf{C}_m$ give the pilot energy of each transmit port, while its off-diagonal entries describe correlations between their pilot sequences. The regularization stabilizes pilot Gram preconditioning under incomplete excitation, and the factor $1/N_A$ scales the correction by the number of receive ports. Note that before pilot Gram preconditioning, the passive block of the adjoint residual is
\begin{equation}\label{asfdu_passive_adjoint}
\sum_{t=1}^{T}(\mathbf{\Theta}_{AP}^{t})^H
\mathbf{R}_m^{t,(l)}(\mathbf{S}_m^{t})^H,
\end{equation}
which is generally nonzero under receive-mode active-passive scattering coupling. These interconnections therefore enable measurement-driven physical residual correction of passive-element channels, which is not possible under the receive-mode observation model of a single-connected RIS. The receive-mode operator $\mathbf{B}^{t}$ models this scattering coupling, while the binary adjacency matrix $\mathbf{A}_{\mathrm{adj}}$ defined in Section~\ref{Sec. Arch} guides the separate learned hardware-graph aggregation. Since the inverse in \eqref{Theta_Y} can produce scattering coupling beyond direct hardware edges, this graph is an architectural prior rather than a replacement for $\mathbf{B}^t$ in the receive-mode observation model.

Then, the direction after pilot Gram preconditioning $\mathbf{G}_m^{(l)}$ is linearly interpolated along the frequency dimension to obtain $\tilde{\mathbf{G}}_m^{(l)}$. The intermediate channel estimate is then
\begin{equation}\label{asfdu_intermediate_state}
\mathbf{Z}_m^{(l)}=\mathbf{X}_m^{(l-1)}
+\mathbf{w}^{(l)}\circ\tilde{\mathbf{G}}_m^{(l)},
\end{equation}
where the Hadamard product $\circ$ broadcasts the step-size vector $\mathbf{w}^{(l)}=[w_{\mathrm{act}}^{(l)}\mathbf{1}_{N_A}^T,\,w_{\mathrm{pas}}^{(l)}\mathbf{1}_{N_P}^T]^T$ over transmit ports. The active and passive step sizes are obtained by clipping their respective trainable scalars to $[10^{-3},2]$, i.e., $w_q^{(l)}=\operatorname{clip}(\omega_q^{(l)},10^{-3},2)$ for $q\in\{\mathrm{act},\mathrm{pas}\}$. For compactness, the subcarrier index is omitted in the following learned refinements, with $\underline{\mathbf{Z}}^{(l)}=[\mathbf{Z}_1^{(l)},\ldots,\mathbf{Z}_{M}^{(l)}]\in\mathbb{C}^{N_I\times N_{\mathrm{tx}}\times M}$ denoting the tensor of subcarrier slices and the other tensor-valued features following the same ordering. Hardware-graph aggregation acts on the element dimension at each subcarrier, and frequency refinement acts along this ordered subcarrier dimension.

The full channel estimate is RMS-normalized as $\bar{\underline{\mathbf{Z}}}^{(l)}=\underline{\mathbf{Z}}^{(l)}/\gamma_{\mathrm{rms}}^{(l)}$ before two parallel learned refinements. Their neural mappings operate on stacked real and imaginary features, with $2N_{\mathrm{tx}}$ real features per element, and return complex channel corrections. Each layer has its own refinement parameters. We use complex notation below for compactness:
\begin{enumerate}
    \item \textit{Hardware-Graph Spatial Refinement $\mathcal{F}_{\mathrm{spa}}(\cdot)$:} Hardware-graph aggregation follows the receive-mode interconnections. Separate active and passive transforms combine these local features with the shared active-observation context.
    \item \textit{Multi-Scale Frequency Refinement $\mathcal{F}_{\mathrm{freq}}(\cdot)$:} Parallel dilated convolutions combine frequency neighborhoods at different scales. A learned active-element mixer supplies a learned frequency context to both channel subsets.
\end{enumerate}
The spatial branch first aggregates graph neighbors as $\underline{\mathbf{U}}^{(l)}=\tilde{\mathbf{A}}_{\mathrm{adj}}\bar{\underline{\mathbf{Z}}}^{(l)}$, where $\tilde{\mathbf{A}}_{\mathrm{adj}}=\mathbf{D}^{-1}\mathbf{A}_{\mathrm{adj}}$ and $\mathbf{D}$ contains the graph degrees. Element ordering is converted to the physical ordering before aggregation and restored afterwards.\footnote{The graph includes diagonal self-loops. A self-loop retains the corresponding element's feature and does not connect two distinct active elements.} Row normalization forms neighborhood averages and limits degree-dependent scaling. Averaging the active subset at each subcarrier gives the shared active-observation context matrix $\mathbf{C}_{\mathrm{spa}}^{(l)}$ over features and subcarriers. With $\operatorname{rep}_{N}(\mathbf{C})$ replicating a context over $N$ element rows, the spatial refinement is defined as
\begin{equation}
    \mathcal{F}_{\text{spa}}(\mathbf{A}_{\text{adj}}, \bar{\underline{\mathbf{Z}}}^{(l)}) = 
    \begin{bmatrix}
    \mathcal{M}_{\text{act}}\Big( \big[ \underline{\mathbf{U}}_{\text{act}}^{(l)}, \, \operatorname{rep}_{N_A}(\mathbf{C}_{\mathrm{spa}}^{(l)}) \big] \Big) \\
    \mathcal{M}_{\text{pas}}\Big( \big[ \underline{\mathbf{U}}_{\text{pas}}^{(l)}, \, \operatorname{rep}_{N_P}(\mathbf{C}_{\mathrm{spa}}^{(l)}) \big] \Big)
    \end{bmatrix},
\end{equation}
where $\mathcal{M}_{\text{act}}$ and $\mathcal{M}_{\text{pas}}$ are separate active and passive MLPs. The shared active-observation context lets all active observations inform the refinement, including observations at ports without a physical graph path to passive nodes. In the frequency branch, a learned mixer across active elements extracts $\mathbf{C}_{\text{freq}}^{(l)}$ from $\bar{\underline{\mathbf{Z}}}_{\text{act}}^{(l)}$. Parallel dilated convolutions then give
\begin{equation}
    \mathcal{F}_{\text{freq}}(\bar{\underline{\mathbf{Z}}}^{(l)}) = 
    \begin{bmatrix}
    \mathcal{C}_{\text{ms, act}}\Big( \big[ \bar{\underline{\mathbf{Z}}}_{\text{act}}^{(l)}, \, \operatorname{rep}_{N_A}(\mathbf{C}_{\text{freq}}^{(l)}) \big] \Big) \\
    \mathcal{C}_{\text{ms, pas}}\Big( \big[ \bar{\underline{\mathbf{Z}}}_{\text{pas}}^{(l)}, \, \operatorname{rep}_{N_P}(\mathbf{C}_{\text{freq}}^{(l)}) \big] \Big)
    \end{bmatrix},
\end{equation}
where $\mathcal{C}_{\text{ms, act}}$ and $\mathcal{C}_{\text{ms, pas}}$ are separate multi-scale convolutional refiners. Hardware-graph aggregation supplies local features, while the shared active-observation context and learned frequency context share information across active observations.
It is worth emphasizing that these contexts are algorithmic operations at the BS, rather than physical interconnections between active elements. Such recovery uses learned spatial correlations, while uniformly distributed active elements can make the shared contexts more representative of spatial variations across the aperture.

Finally, layer-specific gates fuse the two corrections. Let $\mathbf{g}^{(l)}=[g_{\mathrm{act}}^{(l)}\mathbf{1}_{N_A}^{T},g_{\mathrm{pas}}^{(l)}\mathbf{1}_{N_P}^{T}]^{T}$, where each scalar gate is obtained by applying a sigmoid to a trainable parameter. The gates are broadcast over transmit features and subcarriers. Restoring the physical scale gives
\begin{equation}
\begin{aligned}
\underline{\mathbf{X}}^{(l)}=\underline{\mathbf{Z}}^{(l)}
&+\gamma_{\text{rms}}^{(l)}\Big[\mathbf{g}^{(l)}\circ
\mathcal{F}_{\text{spa}}(\mathbf{A}_{\text{adj}},\bar{\underline{\mathbf{Z}}}^{(l)})\\
&\quad+(\mathbf{1}-\mathbf{g}^{(l)})\circ
\mathcal{F}_{\text{freq}}(\bar{\underline{\mathbf{Z}}}^{(l)})\Big].
\end{aligned}
\end{equation}
Each layer thus combines physical residual correction using pilot Gram preconditioning with learned spatial-frequency refinement over the complete grid.

\subsection{Direct Channel Refinement}

The BS observation $\mathbf{Y}_{p2\text{-BS},m}^{t}$ is processed after recovering the BS-RIS and UE-RIS channels. For each scattering matrix configuration represented by $\mathbf{\Theta}^t$, we reconstruct the estimated uplink cascaded channel and subtract its pilot contribution as\footnote{This $N_T\times N_R$ cascaded channel matrix depends on the scattering matrix configuration through $\mathbf{\Theta}^t$, whereas the reduced-coefficient cascaded channel $\mathbf{H}_{\mathrm{Cas},m}$ in Section~\ref{Sec. Sim.} collects the channel products multiplying the independent scattering coefficients.}
\begin{align}
\hat{\mathbf{H}}_{\mathrm{cas},m}^{t}&=
\hat{\mathbf{H}}_{IT,m}^{T}\mathbf{\Theta}^{t}\hat{\mathbf{H}}_{IR,m},\label{asfdu_cascaded_reconstruction}\\
\tilde{\mathbf{Y}}_{p2\text{-BS},m}^{t}&=
\mathbf{Y}_{p2\text{-BS},m}^{t}-\hat{\mathbf{H}}_{\mathrm{cas},m}^{t}\mathbf{S}_{p2,m}^{t}.\label{asfdu_direct_subtraction}
\end{align}
This residual contains the direct channel pilot response, receiver noise, and any remaining cascaded channel estimation error. The residuals and pilots are concatenated over $t=1,\ldots,T$ as in \eqref{asfdu_stacked_pilots}. A pilot pseudoinverse projection followed by linear frequency interpolation yields $\hat{\mathbf{H}}_{TR,m}^{(0)}$. Let $\underline{\hat{\mathbf{H}}}_{TR}^{(0)}=[\hat{\mathbf{H}}_{TR,1}^{(0)},\ldots,\hat{\mathbf{H}}_{TR,M}^{(0)}]$ denote its wideband grid. A multi-scale 1D convolutional refiner $\mathcal{F}_{TR}(\cdot)$ then performs the residual update
\begin{equation}
\underline{\hat{\mathbf{H}}}_{TR}
=\underline{\hat{\mathbf{H}}}_{TR}^{(0)}
+\mathcal{F}_{TR}\big(\underline{\hat{\mathbf{H}}}_{TR}^{(0)}\big).
\end{equation}
Transposing each subcarrier slice gives the downlink direct channel estimate $\hat{\mathbf{H}}_{RT,m}$.

\section{Simulations}\label{Sec. Sim.}

In this section, we evaluate ASFDU under different pilot schemes, numbers and placements of active elements, and interconnection architectures, and compare it with semi-passive and fully-passive baselines.

\subsection{Simulation Setup}
\subsubsection{Simulation Dataset and System Parameters}
We consider a single-user semi-passive BD-RIS-assisted millimeter-wave MIMO-OFDM system operating at $28$ GHz carrier frequency, with $N_T=32$ BS antenna ports, $N_I=32$ BD-RIS elements, and $N_R=2$ UE antenna ports. The BD-RIS is an $8\times4$ UPA. We use the $50$ MHz NR channel bandwidth configuration with $120$ kHz subcarrier spacing (numerology $\mu=3$) and $32$ resource blocks, following 3GPP TS $38.104$, Table~$5.3.2$-$2$ \cite{3gpp2023ts38104}. This gives $M=384$ subcarriers and $8$ slots per $1$ ms subframe, each lasting $0.125$ ms with $14$ OFDM symbols under the normal cyclic prefix configuration~\cite{3gpp2023ts38211}. The data for $10$ UEs are generated as independent single-user datasets, each with its own BS-RIS, RIS-UE, and direct BS-UE channels, and split $7/1/2$ for training, validation, and testing. Each dataset contains $160$ slot-level wideband channel samples, indexed over $20$ subframes. This yields $N_{\mathrm{train}}=1,120$, $N_{\mathrm{valid}}=160$, and $N_{\mathrm{test}}=320$ samples. The BS and BD-RIS are located at $(0,0,25)$ m and $(50,20,10)$ m, respectively. UE locations are uniformly sampled from a $30\times30$ m$^2$ horizontal region centered at $(120,30,1.5)$ m. The channel realizations follow 3GPP CDL models. The BS-RIS link follows non-line-of-sight (NLOS) CDL-C, while the RIS-UE and direct BS-UE links follow NLOS CDL-A. Distance-dependent large-scale path loss is applied separately to all links using the free-space model. The UE speed is $5$ km/h, giving a maximum Doppler shift of approximately $130$ Hz, whereas the BS-RIS link has a maximum Doppler shift of $15$ Hz to represent slower environmental variations.

\subsubsection{Pilot Configuration and Observation Generation}
Unless otherwise specified, we employ a fully-connected semi-passive BD-RIS with uniform placement, $N_A=8$ active elements, and $N_P=24$ passive elements. The default number of scattering matrix configurations is $T=4$. The downlink and uplink pilot subcarrier intervals are fixed as $(12/\rho_{\mathrm{eq}},K_{\mathrm{comb}}^{\mathrm{UL}})=(24,4)$. The downlink pilots use seeded pseudo-random quadrature phase-shift keying (QPSK) symbols, while the uplink pilots use cyclically extended Zadoff-Chu sequences with antenna-dependent phase shifts and pseudo-random sequence hopping. For each scattering matrix configuration, the susceptances of permitted active-passive and passive-passive branches are independently drawn from $\mathcal{N}(0,\sigma_Y^2/2)$, with a common value for both directions of each pair; passive self-admittance susceptances are drawn independently from $\mathcal{N}(0,\sigma_Y^2)$, where $\sigma_Y=10^{-3}\,\mathrm{S}$. We use purely susceptive tunable admittances and matched RF inputs with $Y_{\mathrm{RF},a}=Y_0=1/50\,\mathrm{S}$. The interconnection mask and hardware graph follow Section~\ref{Sec. Arch}. The scattering matrix configurations and pilots are generated once and reused across the training, validation, and testing subsets.

We use normalized frequency-domain pilot-symbol powers of $P_{\mathrm{DL}}=1$ and $P_{\mathrm{UL}}=0.2$. We use a nominal SNR of $10$ dB for training and validation and $\gamma_{\mathrm{SNR}}\in\{0,5,10,15,20\}$ dB for testing. We calculate the complex AWGN variance $\sigma^2$ from the mean squared magnitude of the training-set direct UE-BS channels, the transmit power, and the nominal SNR in the same normalized frequency-domain representation, where the entries of $\mathbf{N}_{p1,m}^t$, $\mathbf{N}_{p2\text{-RIS},m}^t$, and $\mathbf{N}_{p2\text{-BS},m}^t$ are i.i.d. $\mathcal{CN}(0,\sigma^2)$ random variables. The same variance is applied to downlink, uplink RIS, and uplink BS observations, and to both RIS-OFF and RIS-ON observations of the fully-passive baselines. In particular, the cascaded path includes attenuation from both the BS-RIS and RIS-UE channels and is evaluated against the same noise variance, rather than being assigned a separate cascaded channel SNR.

\subsubsection{ASFDU Implementation and Model Training}
ASFDU uses $8$ unfolded layers per RIS-related channel estimation branch and a hidden feature dimension of $128$. The active-element prior generator employs two hidden fully connected layers with widths $512$ and $256$. Within each unfolded layer, the multi-scale frequency refinement module comprises three parallel convolutions with kernel size $5$ and dilation rates $1$, $2$, and $4$, followed by a fusion convolution with kernel size $3$. 

The network is trained in a supervised manner using the generated physical channels as labels, with the objective to minimize the sum of the NMSE losses for the BS-RIS, RIS-UE, and direct BS-UE channels. We use the Adam optimizer with a fixed learning rate of $6\times10^{-5}$ and a mini-batch size of $4$. Training runs for at most $300$ epochs, with gradient norms clipped to $0.5$ and early stopping once more than $50$ epochs have elapsed without an improvement in validation loss.

\subsubsection{Evaluation Metrics}
For ASFDU and all semi-passive baselines, we evaluate the NMSEs of the three channels $\mathbf{H}_{RT}$, $\mathbf{H}_{IT}$, and $\mathbf{H}_{RI}$ with 
\begin{equation}\label{eq:sim_nmse}
\begin{aligned}
e_{\ell}^{(j)}
&=\frac{\sum_{m=1}^{M}
\|\widehat{\mathbf{H}}_{\ell,m}^{(j)}-\mathbf{H}_{\ell,m}^{(j)}\|_F^2}
{\sum_{m=1}^{M}\|\mathbf{H}_{\ell,m}^{(j)}\|_F^2},\\
\mathrm{NMSE}_{\ell}
&=10\log_{10}\!\left(\frac{1}{N_{\mathrm{test}}}
\sum_{j=1}^{N_{\mathrm{test}}}e_{\ell}^{(j)}\right).
\end{aligned}
\end{equation}
where $\ell\in\{RT,IT,RI\}$, $e_{\ell}^{(j)}$ is the linear NMSE of test sample $j$, and $\mathrm{NMSE}_{\ell}$ refers to the reported NMSE in dB.

For comparison with fully-passive estimators LS~\cite{li2024channel} and linear minimum mean-square error (LMMSE)~\cite{wang2025lowoverhead}, we evaluate the direct channel $\mathbf{H}_{RT}$ and the reduced-coefficient cascaded channel $\mathbf{H}_{\mathrm{Cas},m}\in\mathbb{C}^{N_RN_T\times N_I(N_I+1)/2}$ defined by~\cite[eqs.~(7)-(9)]{peng2026joint}, specialized to one group of $N_I$ elements and applied per subcarrier. This representation combines channel terms sharing the same scattering coefficient without altering the cascaded channel response. The NMSE of $\mathbf{H}_{\mathrm{Cas}}$ is calculated from \eqref{eq:sim_nmse} with $\ell=\mathrm{Cas}$.

Training overhead is measured by the occupied pilot RE count $N_{\mathrm{RE}}$ in \eqref{pilot_RE_overhead} and the total training duration $\tau_{\mathrm{total}}$ in \eqref{tau_total}. We allocate $N_{\mathrm{symb}}^{\mathrm{GP}}=1$ guard symbol per training block, consistent with the single flexible symbol in the $11$D-$1$F-$2$U slot format $31$ of 3GPP TS $38.213$, Table~$11.1.1$-$1$ \cite{3gpp2023ts38213}. With $T=4$, interleaved pilot training occupies $448$ pilot REs and eight pilot-bearing symbols, plus four guard symbols, giving $\tau_{\mathrm{total}}=12$ symbol durations.

\subsection{Comparison with the 3GPP Standard Pilot Scheme}
The 3GPP standard pilot scheme employs a cdm8-FD2-TD4 CSI-RS mapping in the downlink and a cyclic-shifted SRS mapping in the uplink, following the multiplexing principles in 3GPP TS~$38.211$\cite{3gpp2023ts38211}.

\begin{figure}[!t]
\centering
\includegraphics[width=0.88\columnwidth]{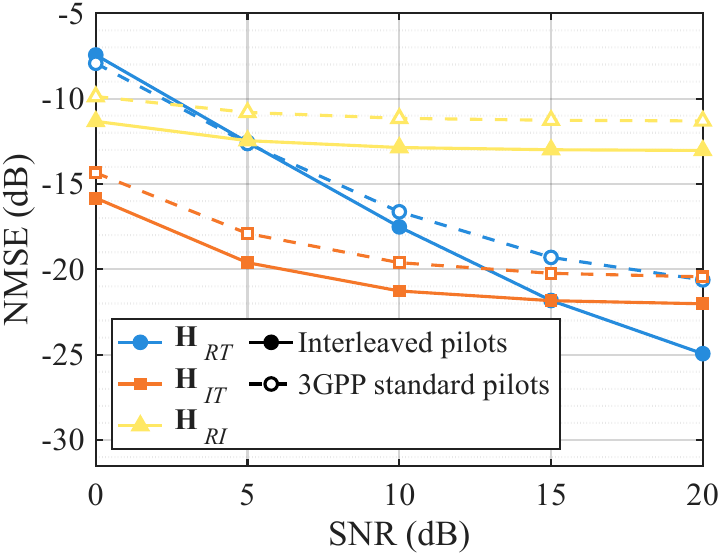}
\caption{NMSE performance of ASFDU with the proposed spatial-frequency interleaved pilot scheme and 3GPP standard pilot scheme.}
\label{fig:interleaved_standard_nmse}
\end{figure}

In Fig.~\ref{fig:interleaved_standard_nmse}, the proposed spatial-frequency interleaved pilot scheme outperforms the standard mapping for both RIS-related channels throughout the plotted SNR range. At $0$ dB, the gains are both around $1.5$ dB for $\mathbf{H}_{IT}$ and $\mathbf{H}_{RI}$. At $20$ dB, ASFDU reaches $-22$ and $-13$ dB with the interleaved pilot scheme, yielding gains of $1.6$ and $1.7$ dB, respectively, compared with the 3GPP standard pilot scheme. For $\mathbf{H}_{RT}$, the 3GPP standard pilot scheme provides an advantage of around $0.5$ dB at $0$ dB SNR, while the two schemes have comparable NMSE at $5$ dB. From $10$ dB onward, the interleaved pilot scheme performs better for all three channels. At $20$ dB, it provides an NMSE improvement over $4$ dB on the direct channel compared with the 3GPP standard pilot scheme. 

Consistent with Section~\ref{Sec. Pilot}, interleaved pilots provide separated transmit-port observations at each occupied RE, whereas standard CSI-RS and SRS mappings multiplex ports through cover codes or cyclic phase shifts. The flatter 3GPP standard pilot scheme curves at high SNR suggest that recovery from the multiplexed observations, rather than additive noise alone, limits the achieved accuracy. Improved RIS-related channel estimates also improve cascaded channel reconstruction and subsequent direct-channel refinement.

\subsection{Impact of the Number of Active Elements}
We consider $N_A\in\{2,4,8,16\}$ active elements, which are uniformly distributed over the $N_I=32$ physical element positions of the fully-connected BD-RIS. The number of scattering matrix configurations is fixed at $T=16$ for all $N_A$ to isolate the active-element effect.

\begin{figure}[!t]
\centering
\includegraphics[width=0.88\columnwidth]{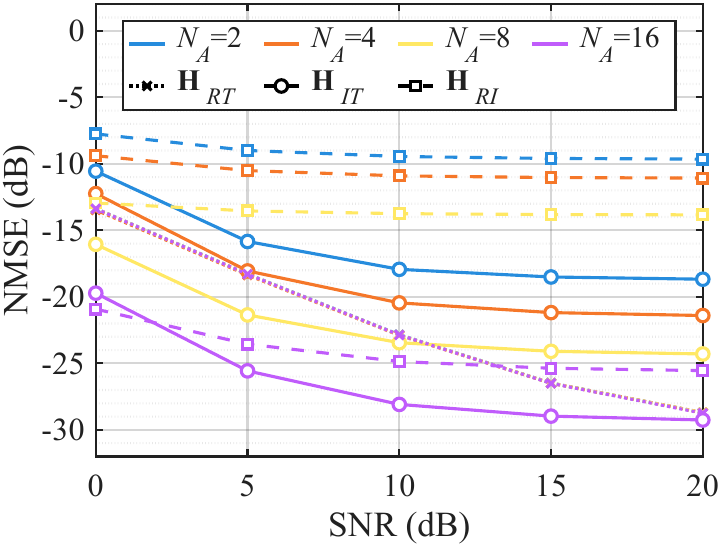}
\caption{NMSE performance versus the nominal SNR for different numbers of uniformly placed active elements, with $T=16$ fixed for all cases.}
\label{fig:nmse_active_elements}
\end{figure}

As shown in Fig.~\ref{fig:nmse_active_elements}, increasing $N_A$ improves estimation of both RIS-related channels throughout the SNR range. Increasing $N_A$ from $2$ to $16$ improves $\mathbf{H}_{IT}$ and $\mathbf{H}_{RI}$ estimation by around $9$ and $13$ dB, respectively, at $0$ dB, and by around $10.5$ and $16$ dB, respectively, at $20$ dB. More active elements provide additional spatially distributed observations in each training block and reduce the number of passive-element channels requiring extrapolation. In the fully-connected architecture, passive-element channel responses also enter these observations through active-passive interconnections. Thus, fewer active elements reduce RF-chain cost but provide sparser spatial observations and increase the extrapolation burden for passive-element responses. The resulting high-SNR flattening of the RIS-related channel NMSE curves for smaller active subsets indicates an extrapolation-limited error floor, rather than a purely noise-limited regime. The four $\mathbf H_{RT}$ curves nearly coincide: the physical direct channel is independent of $N_A$, although cascaded channel reconstruction and subtraction can indirectly affect its estimate.

\subsection{Impact of Active-Element Placement and the Interconnection Architecture}
We next examine the placement and interconnection principles in Section~\ref{Sec. Arch} under a fixed number of active elements $N_A=8$ and a fixed number of scattering matrix configurations $T=4$. We compare uniform, centered, and edge active-element placements for the fully-connected, tridiagonal, and arrowhead architectures, with the single-connected architecture as a reference.

\begin{figure}[!t]
\centering
\includegraphics[width=0.88\columnwidth]{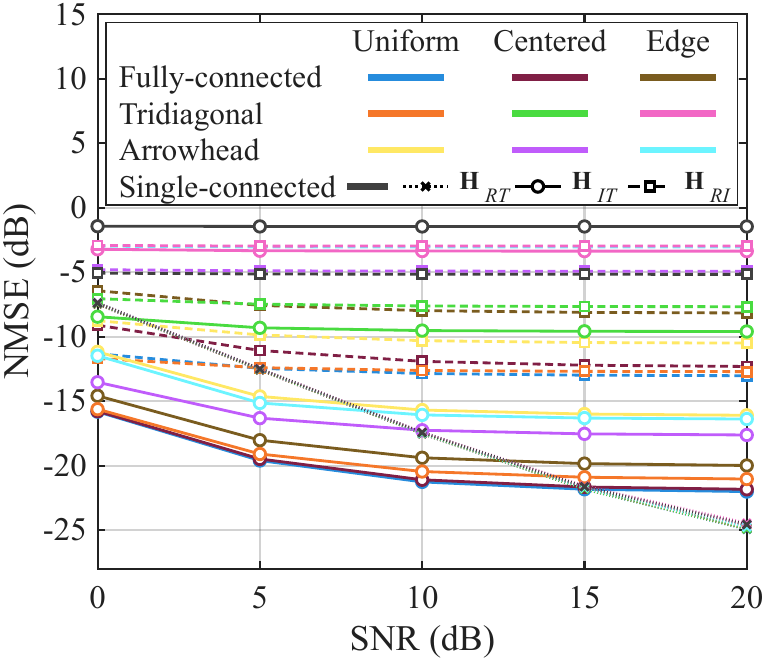}
\caption{NMSE performance for different active-element placements and semi-passive BD-RIS interconnection architectures.}
\label{fig:nmse_architecture_placement}
\end{figure}

Fig.~\ref{fig:nmse_architecture_placement} shows that the direct-channel NMSE is nearly unaffected by architecture and placement: at $20$ dB, the maximum spread among the $\mathbf{H}_{RT}$ curves is only around $0.5$ dB.

The fully-connected comparison isolates placement effects under identical receive-mode interconnection counts, with uniform placement generally performing best. At $20$ dB, uniform and centered placements both achieve around $-22$ dB for $\mathbf{H}_{IT}$, compared with around $-20$ dB for edge placement. The $\mathbf{H}_{RI}$ NMSEs for uniform, centered, and edge placements are $-13.0$, $-12.3$, and $-8.2$ dB, respectively. Dense coupling therefore does not eliminate the importance of spatial correlation and representative active observations.

The tridiagonal architecture is highly sensitive to placement. At $20$ dB, uniform placement achieves around $-21$ dB for $\mathbf{H}_{IT}$ and $-12.7$ dB for $\mathbf{H}_{RI}$, both within $1$ dB of the uniformly placed fully-connected semi-passive BD-RIS reference at the same active-element count, with only $K_{AP}^{\mathrm{rec}}=2N_A-1=15$ spatially distributed active-passive interconnections. Centered placement provides two active-passive boundaries, compared with one for edge placement, and outperforms it in estimating both RIS-related channels. With suitable active-element placement, the tridiagonal architecture thus achieves channel estimation accuracy close to that of the fully-connected architecture while requiring only $63$ rather than $528$ TACs, an $88.1\%$ reduction.

For the arrowhead architecture, centered placement performs best for $\mathbf{H}_{IT}$, whereas uniform placement performs best for $\mathbf{H}_{RI}$. At $20$ dB, centered placement reaches $-17.6$ dB for $\mathbf{H}_{IT}$, compared with around $-16$ dB for uniform and edge placements. Centered placement has $K_{AP}^{\mathrm{rec}}=8$, compared with $24$ for uniform and edge placements, but connects every active element to the passive graph rather than only one. For $\mathbf{H}_{RI}$, the arrowhead architecture with uniform placement reaches around $-10.5$ dB at $20$ dB, outperforming centered and edge placements by around $5.5$ and $7.5$ dB, respectively. The uniformly distributed active observations cover more of the BD-RIS aperture and reduce spatial mismatch for the more variable RIS-UE channel. Despite their identical circuit complexity, the tridiagonal and arrowhead architectures exhibit different channel estimation performance. With uniform active-element placement at $20$ dB SNR, the tridiagonal architecture outperforms the arrowhead architecture by approximately $5$ and $2.2$ dB in estimating $\mathbf{H}_{IT}$ and $\mathbf{H}_{RI}$, respectively, despite having fewer active-passive interconnections ($15$ versus $24$). This advantage can be attributed in part to the distribution of active-passive interconnections across all active elements in the tridiagonal architecture, whereas the arrowhead architecture concentrates them at a single active element. These results corroborate the design considerations in Remark~\ref{rem:interconnection_architecture}, highlighting the importance of jointly designing active-element placement and interconnection architecture.

The single-connected architecture exhibits an almost SNR-independent $\mathbf{H}_{IT}$ floor around $-1.5$ dB. Its passive-element channel responses do not enter local pilot observations through internal scattering, so their recovery relies on learned channel priors.

\subsection{Comparisons with Baselines}

\subsubsection{Semi-Passive Baselines}
\begin{figure}[!t]
\centering
\includegraphics[width=0.88\columnwidth]{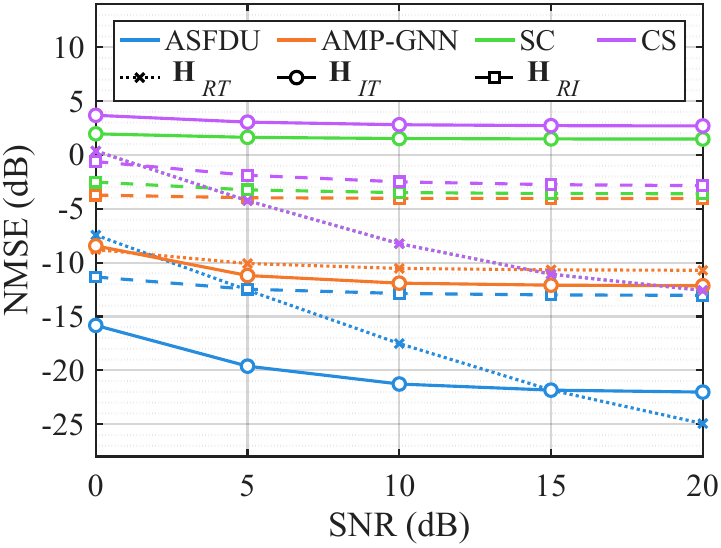}
\caption{NMSE comparison with semi-passive baselines.}
\label{fig:nmse_baselines_semi_passive}
\end{figure}

Fig.~\ref{fig:nmse_baselines_semi_passive} compares ASFDU with a GNN-enhanced approximate message passing (AMP-GNN) baseline adapted for channel estimation~\cite{he2024message}, spatial-correlation-based estimation (SC)~\cite{lee2023channel}, and compressive-sensing-based estimation (CS)~\cite{taha2021enabling}. These methods use the same interleaved pilot observations and overhead as ASFDU, with $N_{\mathrm{RE}}=448$ and $\tau_{\mathrm{total}}=12$ OFDM symbol durations including the GP.

ASFDU provides the lowest NMSE for both RIS-related channels over the SNR range. At $20$ dB, its $\mathbf{H}_{IT}$ and $\mathbf{H}_{RI}$ NMSEs are around $-22$ and $-13$ dB, corresponding to gains of around $10$ and $9$ dB over AMP-GNN. SC and CS yield $\mathbf{H}_{IT}$ NMSEs of $1.5$ and $2.7$ dB, respectively, and $\mathbf{H}_{RI}$ NMSEs of $-3.6$ and $-2.8$ dB. The SC and CS implementations treat pilot-projected features as physical active-element channel samples, neglecting the mixing of active- and passive-element responses by the receive-mode operators $\mathbf{B}^t$. The much sparser per-port sampling of the $32$-port BS-RIS channel also helps explain its greater degradation relative to the two-port RIS-UE channel. For $\mathbf{H}_{RT}$, AMP-GNN is more accurate at $0$ dB, reaching $-8.8$ dB compared with around $-7.5$ dB for ASFDU. ASFDU performs better from $5$ dB onward and achieves around $-25$ dB at $20$ dB, improving upon AMP-GNN by around $14$ dB and upon SC and CS by around $12$ dB. 

\subsubsection{Fully-Passive Baselines}
\begin{figure}[!t]
\centering
\includegraphics[width=0.88\columnwidth]{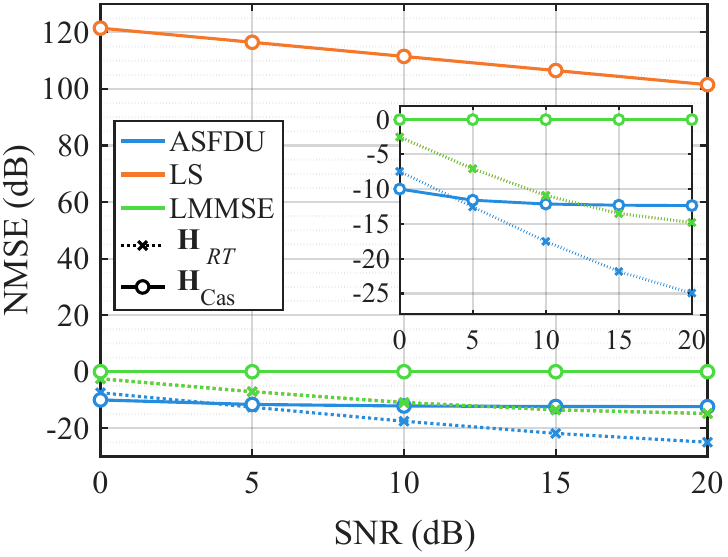}
\caption{NMSE comparison for the direct channel and reduced-coefficient cascaded channel with fully-passive LS and LMMSE baselines. The main axes retain the complete LS range; the inset magnifies the low-NMSE region.}
\label{fig:nmse_baselines_fully_passive}
\end{figure}

Fig.~\ref{fig:nmse_baselines_fully_passive} compares ASFDU with the fully-passive LS~\cite{li2024channel} and LMMSE~\cite{wang2025lowoverhead} baselines. LS and LMMSE first estimate the direct channel during RIS-OFF training, then subtract its estimated contribution from the RIS-ON observations for cascaded channel estimation. For ASFDU, the reduced-coefficient cascaded channel estimate is constructed from the two individually recovered physical channels following~\cite[eqs.~(6) and~(9)]{peng2026joint}. ASFDU uses $448$ pilot REs and $12$ symbol durations including the GP. The uplink-only LS and LMMSE protocols use $1,058$ and $256$ symbol durations, respectively, corresponding to $101,568$ and $24,576$ pilot REs at $96$ occupied subcarriers per symbol. The LMMSE total comprises two RIS-OFF symbols and two RIS-ON phases with $\tau_1=158$ and $\tau_2=96$ symbols. These uplink-only protocols require no DL-UL GP.

The LS reduced-coefficient cascaded channel NMSE decreases from around $121.5$ dB at $0$ dB SNR to around $101.5$ dB at $20$ dB. With direct-link-referenced noise, the double-path-loss cascaded channel response is weak, and subtracting the estimated direct channel contribution introduces further residuals. These errors remain large relative to the cascaded channel target under the LS training and interpolation procedure. The LMMSE reduced-coefficient cascaded channel NMSE remains around $0$ dB, indicating error energy comparable to the target energy and consistent with strong shrinkage toward a near-zero estimate. In contrast, ASFDU improves from around $-10$ dB at $0$ dB SNR to $-12.4$ dB at $20$ dB. This improvement benefits from separate estimation of the BS-RIS and RIS-UE channels using locally received pilots at active elements, avoiding direct estimation of the cascaded channel subject to substantial two-hop attenuation.

LS and LMMSE yield nearly identical direct channel NMSEs since they use the same RIS-OFF estimation procedure. At $20$ dB SNR, ASFDU improves direct channel NMSE by around $10$ dB and achieves much better cascaded channel estimation with lower pilot overhead, at the cost of additional RF chains.

\section{Conclusion}\label{Sec. Con.}
This work has demonstrated that BD-RIS interconnections can serve not only for wave manipulation but also for channel estimation. By coupling passive-element channel responses into pilot observations at active elements, semi-passive BD-RIS enables separate estimation of the BS-RIS and RIS-UE channels without directly estimating the high-dimensional cascaded channel. We characterized how the number and placement of active elements and the interconnection architecture jointly shape spatial sampling, active-passive connectivity, and the tradeoff between channel estimation performance and hardware cost. For wideband MIMO-OFDM systems, we designed a spatial-frequency interleaved pilot scheme that requires only one downlink and one uplink OFDM symbol per scattering matrix configuration. We also developed ASFDU to recover individual channels from the resulting incomplete observations by exploiting received pilot signals, BD-RIS interconnections, and spatial-frequency channel correlations. Furthermore, separate estimation of the BS-RIS and RIS-UE channels enables cascaded channel reconstruction without prior direct channel estimation, avoiding errors associated with direct-channel subtraction.
Numerical evaluations demonstrated the effectiveness of the proposed designs. The spatial-frequency interleaved pilot scheme improved the BS-RIS and RIS-UE channel estimation accuracy over the 3GPP standard pilot scheme. The proposed framework also outperformed the fully-passive LS and LMMSE baselines in cascaded channel estimation accuracy while requiring substantially lower pilot overhead. The results further highlighted the importance of spatially distributed active observations, even with dense interconnections, and of both the number and distribution of active-passive interconnections in sparse-connected architectures. In particular, at the same active-element count, the tridiagonal architecture with uniform placement achieved comparable RIS-related channel estimation accuracy to the uniformly placed fully-connected semi-passive BD-RIS, while requiring $88.1\%$ fewer tunable admittance components. These findings underscored the importance of jointly considering active-element placement and interconnection architecture to balance channel estimation performance and circuit complexity.

\appendices

\section{Multiport Network Analysis for Semi-Passive BD-RIS}\label{App. Net. Analysis}

OFDM represents the wideband frequency-selective propagation channel as $M$ parallel narrowband subcarrier channels, each modeled as frequency-flat. The following multiport analysis applies to one such subcarrier channel, with the index $m$ omitted for readability. The semi-passive BD-RIS reconfigurable network is assumed to have a frequency-flat scattering response over the operating bandwidth, with $\mathbf{\Theta}$ and its active and passive blocks common to all subcarriers.

The semi-passive BD-RIS-assisted MIMO channel can be modeled as an $N$-port network with $N=N_T+N_I+N_R$. The $N$-port network can be characterized by a scattering matrix $\mathbf{S}\in\mathbb{C}^{N\times N}$ as in~\cite{pozar2011microwave}
\begin{equation}\label{network_scattering_matrix}
\mathbf{S}=\left[\begin{array}{cccc}
\mathbf{S}_{TT} & \mathbf{S}_{TA} & \mathbf{S}_{TP} & \mathbf{S}_{TR}\\
\mathbf{S}_{AT} & \mathbf{S}_{AA} & \mathbf{S}_{AP} & \mathbf{S}_{AR}\\
\mathbf{S}_{PT} & \mathbf{S}_{PA} & \mathbf{S}_{PP} & \mathbf{S}_{PR}\\
\mathbf{S}_{RT} & \mathbf{S}_{RA} & \mathbf{S}_{RP} & \mathbf{S}_{RR}
\end{array}\right]
\end{equation}
where $\mathbf{S}_{TT}\in\mathbb{C}^{N_T \times N_T}$, $\mathbf{S}_{AA}\in\mathbb{C}^{N_A \times N_A}$, $\mathbf{S}_{PP}\in\mathbb{C}^{N_P \times N_P}$, $\mathbf{S}_{RR}\in\mathbb{C}^{N_R \times N_R}$ denote the scattering matrices of the antenna arrays at the BS, the active elements of the BD-RIS, the passive elements of the BD-RIS, and the UE, respectively; the diagonal entries of $\mathbf{S}_{TT}$, $\mathbf{S}_{AA}$, $\mathbf{S}_{PP}$, and $\mathbf{S}_{RR}$ are the antenna reflection coefficients while the off-diagonal entries indicate antenna mutual coupling; the entries of $\mathbf{S}_{PA}\in\mathbb{C}^{N_P \times N_A}$ and $\mathbf{S}_{AP}\in\mathbb{C}^{N_A \times N_P}$ denote the antenna mutual coupling among the active elements and the passive elements of the BD-RIS; $\mathbf{S}_{RT}\in\mathbb{C}^{N_R \times N_T}$, $\mathbf{S}_{AT}\in\mathbb{C}^{N_A \times N_T}$, $\mathbf{S}_{PT}\in\mathbb{C}^{N_P \times N_T}$, $\mathbf{S}_{RA}\in\mathbb{C}^{N_R \times N_A}$, and $\mathbf{S}_{RP}\in\mathbb{C}^{N_R \times N_P}$ denote the transmission scattering matrices from the BS to the UE, from the BS to the active elements of the BD-RIS, from the BS to the passive elements of the BD-RIS, from the active elements of the BD-RIS to the UE, and from the passive elements of the BD-RIS to the UE, respectively; $\mathbf{S}_{TR} \in \mathbb{C}^{N_T \times N_R}$, $\mathbf{S}_{TA} \in \mathbb{C}^{N_T \times N_A}$, $\mathbf{S}_{TP} \in \mathbb{C}^{N_T \times N_P}$, $\mathbf{S}_{AR} \in \mathbb{C}^{N_A \times N_R}$, and $\mathbf{S}_{PR} \in \mathbb{C}^{N_P \times N_R}$ denote the transmission scattering matrices from the UE to the BS, from the active elements of the BD-RIS to the BS, from the passive elements of the BD-RIS to the BS, from the UE to the active elements of the BD-RIS, and from the UE to the passive elements of the BD-RIS, respectively. And due to the reciprocity of the wireless channel, we have $\mathbf{S} = \mathbf{S}^T$, implying that $\mathbf{S}_{PA} = \mathbf{S}_{AP}^T$, $\mathbf{S}_{RT} = \mathbf{S}_{TR}^T$, $\mathbf{S}_{AT} = \mathbf{S}_{TA}^T$, $\mathbf{S}_{PT} = \mathbf{S}_{TP}^T$, $\mathbf{S}_{RA} = \mathbf{S}_{AR}^T$, and $\mathbf{S}_{RP} = \mathbf{S}_{PR}^T$.

During the downlink transmission, let $\mathbf{a}\in\mathbb{C}^{N\times1}$ and $\mathbf{b}\in\mathbb{C}^{N\times1}$ be the incident and reflected waves at the $N$ ports, respectively, with
\begin{equation}
\mathbf{a}=\left[\begin{array}{l}
\mathbf{a}_{T}\\
\mathbf{a}_{A}\\
\mathbf{a}_{P}\\
\mathbf{a}_{R}
\end{array}\right],\ \mathbf{b}=\left[\begin{array}{l}
\mathbf{b}_{T}\\
\mathbf{b}_{A}\\
\mathbf{b}_{P}\\
\mathbf{b}_{R}
\end{array}\right],
\end{equation}
where $\mathbf{a}_{T}=[a_{T,1},a_{T,2},\ldots,a_{T,N_T}]^{T} \in \mathbb{C}^{N_T\times1}$, $\mathbf{a}_{A}=[a_{A,i}]_{i \in \mathcal{A}}^{T} \in \mathbb{C}^{N_A\times1}$, $\mathbf{a}_{P}=[a_{P,i}]_{i \in \mathcal{P}}^{T} \in \mathbb{C}^{N_P\times1}$, and $\mathbf{a}_{R}=[a_{R,1},a_{R,2},\ldots,a_{R,N_R}]^{T} \in \mathbb{C}^{N_R\times1}$ denote the incident waves of the antennas at the BS, the active elements of the BD-RIS, the passive elements of the BD-RIS, and the UE, respectively, while $\mathbf{b}_{T}=[b_{T,1},b_{T,2},\ldots,b_{T,N_T}]^{T} \in \mathbb{C}^{N_T\times1}$, $\mathbf{b}_{A}=[b_{A,i}]_{i \in \mathcal{A}}^{T} \in \mathbb{C}^{N_A\times1}$, $\mathbf{b}_{P}=[b_{P,i}]_{i \in \mathcal{P}}^{T} \in \mathbb{C}^{N_P\times1}$, and $\mathbf{b}_{R}=[b_{R,1},b_{R,2},\ldots,b_{R,N_R}]^{T} \in \mathbb{C}^{N_R\times1}$ denote the reflected waves of the antennas at the BS, the active elements of the BD-RIS, the passive elements of the BD-RIS, and the UE, respectively. As such, we have
\begin{align}
\mathbf{b} &= \mathbf{S}\mathbf{a},\label{bSa} \\
\mathbf{a}_T &= \mathbf{b}_{s,T} + \mathbf{\Gamma}_T\mathbf{b}_T,\label{down_T} \\
\mathbf{a}_R &= \mathbf{\Gamma}_R\mathbf{b}_R,\label{down_R} \\
\begin{bmatrix}\mathbf{a}_{A}\\
\mathbf{a}_{P}\end{bmatrix} &= \begin{bmatrix}\mathbf{\Theta}_{AA}&\mathbf{\Theta}_{AP}\\
\mathbf{\Theta}_{PA}&\mathbf{\Theta}_{PP}\end{bmatrix}\begin{bmatrix}\mathbf{b}_{A}\\
\mathbf{b}_{P}\end{bmatrix},\label{down_I}
\end{align}
where $\mathbf{v}_{s,T}=[v_{s,1},v_{s,2},\ldots,v_{s,N_T}]^T\in\mathbb{C}^{N_T\times1}$ is the source-voltage vector and the source wave vector is
\begin{equation}\label{source_wave_vector}
\mathbf{b}_{s,T}=\frac{1}{2}(\mathbf{I}_{N_T}-\mathbf{\Gamma}_T)\mathbf{v}_{s,T}.
\end{equation}
The diagonal matrices $\mathbf{\Gamma}_T\in\mathbb{C}^{N_T\times N_T}$ and $\mathbf{\Gamma}_R\in\mathbb{C}^{N_R\times N_R}$ contain the reflection coefficients of the BS source impedances and UE load impedances, respectively, with
\begin{align}
\left[\mathbf{\Gamma}_{T}\right]_{n_{T},n_{T}}=\frac{Z_{T,n_{T}}-Z_{0}}{Z_{T,n_{T}}+Z_{0}}, \\
\left[\mathbf{\Gamma}_{R}\right]_{n_{R},n_{R}}=\frac{Z_{R,n_{R}}-Z_{0}}{Z_{R,n_{R}}+Z_{0}},
\end{align}
where $Z_{T,n_{T}}$ and $Z_{R,n_{R}}$, $\forall n_T=1,2,\ldots,N_T$ and $\forall n_R=1,2,\ldots,N_R$, denote the $n_T$-th source impedance at the BS and the $n_R$-th load impedance at the UE, respectively, and $Z_0$ is the reference impedance, which is usually set as $Z_0 = 50 \ \Omega$.
According to (\ref{down_I}), we have
\begin{align}
\mathbf{a}_A &= \mathbf{\Theta}_{AA} \mathbf{b}_A + \mathbf{\Theta}_{AP} \mathbf{b}_P, \label{down_A} \\ 
\mathbf{a}_P &= \mathbf{\Theta}_{PA} \mathbf{b}_A + \mathbf{\Theta}_{PP} \mathbf{b}_P. \label{down_P}
\end{align}
Combining (\ref{bSa}), (\ref{down_T}), (\ref{down_R}), (\ref{down_A}), and (\ref{down_P}), we have
\begin{equation}\label{ab_Gammab}
\mathbf{a}=\bar{\mathbf{b}} + \mathbf{\Gamma}\mathbf{b},
\end{equation}
and
\begin{equation}\label{aTb_}
\mathbf{b}=\underbrace{\mathbf{S}\left(\mathbf{I}-\mathbf{\Gamma}\mathbf{S}\right)^{-1}}_{\mathbf{T}\in\mathbb{C}^{N\times N}}\bar{\mathbf{b}},
\end{equation}
where $\bar{\mathbf{b}}$, $\mathbf{\Gamma}$, and $\mathbf{T}$ are respectively given by
\begin{equation}
\bar{\mathbf{b}}=\left[\begin{array}{c}
\mathbf{b}_{s,T}\\
\mathbf{0}\\
\mathbf{0}\\
\mathbf{0}
\end{array}\right],
\end{equation}
\begin{equation}\label{Gamma}
\mathbf{\Gamma}=\left[\begin{array}{cccc}
\mathbf{\Gamma}_{T} & \mathbf{0} & \mathbf{0} & \mathbf{0}\\
\mathbf{0} & \mathbf{\Theta}_{AA} & \mathbf{\Theta}_{AP} & \mathbf{0}\\
\mathbf{0} & \mathbf{\Theta}_{PA} & \mathbf{\Theta}_{PP} & \mathbf{0}\\
\mathbf{0}  & \mathbf{0} & \mathbf{0} & \mathbf{\Gamma}_{R}
\end{array}\right],
\end{equation}
\begin{equation}\label{T}
\mathbf{T}=\left[\begin{array}{cccc}
\mathbf{T}_{TT} & \mathbf{T}_{TA} & \mathbf{T}_{TP} & \mathbf{T}_{TR}\\
\mathbf{T}_{AT} & \mathbf{T}_{AA} & \mathbf{T}_{AP} & \mathbf{T}_{AR}\\
\mathbf{T}_{PT} & \mathbf{T}_{PA} & \mathbf{T}_{PP} & \mathbf{T}_{PR}\\
\mathbf{T}_{RT} & \mathbf{T}_{RA} & \mathbf{T}_{RP} & \mathbf{T}_{RR}
\end{array}\right].
\end{equation}
As such, we can rewrite $\mathbf{b}_{T}$, $\mathbf{b}_{R}$, $\mathbf{b}_{A}$, and $\mathbf{b}_{P}$ as
\begin{align}
\mathbf{b}_{T}&=\mathbf{T}_{TT}\mathbf{b}_{s,T}, \label{b_T}\\
\mathbf{b}_{R}&=\mathbf{T}_{RT}\mathbf{b}_{s,T}, \label{b_R}\\
\mathbf{b}_{A}&=\mathbf{T}_{AT}\mathbf{b}_{s,T}, \label{b_A}\\
\mathbf{b}_{P}&=\mathbf{T}_{PT}\mathbf{b}_{s,T}. \label{b_P}
\end{align}

We apply the assumptions stated in Section~\ref{Sec. Sys.} in the following order:
\begin{enumerate}
\item \emph{Directional unilateral approximation.} For downlink transmission, we neglect reverse propagation feedback and set $\mathbf{S}_{TA}=\mathbf{0}$, $\mathbf{S}_{TP}=\mathbf{0}$, $\mathbf{S}_{TR}=\mathbf{0}$, $\mathbf{S}_{AR}=\mathbf{0}$, and $\mathbf{S}_{PR}=\mathbf{0}$. For uplink transmission, the UE is the transmitter and the BS is the receiver. The corresponding unilateral reduction sets $\mathbf{S}_{RA}=\mathbf{0}$, $\mathbf{S}_{RP}=\mathbf{0}$, $\mathbf{S}_{RT}=\mathbf{0}$, $\mathbf{S}_{AT}=\mathbf{0}$, and $\mathbf{S}_{PT}=\mathbf{0}$. These two lists of zero blocks are used in separate directional derivations, while the underlying physical propagation network remains reciprocal.
\item \emph{Antenna matching and mutual coupling.} Under the preceding approximation, perfect antenna matching and negligible antenna mutual coupling at the BS, BD-RIS, and UE give $\mathbf{S}_{TT}=\mathbf{0}$, $\mathbf{S}_{AA}=\mathbf{0}$, $\mathbf{S}_{PP}=\mathbf{0}$, $\mathbf{S}_{AP}=\mathbf{0}$, $\mathbf{S}_{PA}=\mathbf{0}$, and $\mathbf{S}_{RR}=\mathbf{0}$.
\item \emph{Source and load matching.} All BS/UE source and load impedances equal $Z_0$, giving $\mathbf{\Gamma}_T=\mathbf{0}$ and $\mathbf{\Gamma}_R=\mathbf{0}$.
\end{enumerate}

For the downlink, these assumptions simplify $\mathbf{\Gamma}$, $\mathbf{S}$, and $\left(\mathbf{I}-\mathbf{\Gamma}\mathbf{S}\right)^{-1}$ as

\begin{equation}\label{sim_Gamma}
\mathbf{\Gamma}=\left[\begin{array}{cccc}
\mathbf{0} & \mathbf{0} & \mathbf{0} & \mathbf{0}\\
\mathbf{0} & \mathbf{\Theta}_{AA} & \mathbf{\Theta}_{AP} & \mathbf{0}\\
\mathbf{0} & \mathbf{\Theta}_{PA} & \mathbf{\Theta}_{PP} & \mathbf{0}\\
\mathbf{0} & \mathbf{0} & \mathbf{0} & \mathbf{0}
\end{array}\right],
\end{equation}
\begin{equation}\label{sim_S}
\mathbf{S}=\left[\begin{array}{cccc}
\mathbf{0} & \mathbf{0} & \mathbf{0} & \mathbf{0}\\
\mathbf{S}_{AT} & \mathbf{0} & \mathbf{0} & \mathbf{0}\\
\mathbf{S}_{PT} & \mathbf{0} & \mathbf{0} & \mathbf{0}\\
\mathbf{S}_{RT} & \mathbf{S}_{RA} & \mathbf{S}_{RP} & \mathbf{0}
\end{array}\right],
\end{equation}
\begin{align}\label{sim_I}
&\left(\mathbf{I}-\mathbf{\Gamma}\mathbf{S}\right)^{-1} = \notag \\
&\left[\begin{array}{cccc}
\mathbf{I} & \mathbf{0} & \mathbf{0} & \mathbf{0}\\
\mathbf{\Theta}_{AA}\mathbf{S}_{AT} + \mathbf{\Theta}_{AP}\mathbf{S}_{PT} & \mathbf{I} & \mathbf{0} & \mathbf{0}\\
\mathbf{\Theta}_{PA}\mathbf{S}_{AT} + \mathbf{\Theta}_{PP}\mathbf{S}_{PT} & \mathbf{0} & \mathbf{I} & \mathbf{0}\\
\mathbf{0} & \mathbf{0} & \mathbf{0} & \mathbf{I}
\end{array}\right],
\end{align}
such that
\begin{align}
\mathbf{T}_{TT} &= \mathbf{0}, \label{T_TT} \\
\mathbf{T}_{RT} &= \mathbf{S}_{RT} + \mathbf{S}_{RA}(\mathbf{\Theta}_{AA}\mathbf{S}_{AT} + \mathbf{\Theta}_{AP}\mathbf{S}_{PT}) \notag \\
&\ \ \ + \mathbf{S}_{RP}(\mathbf{\Theta}_{PA}\mathbf{S}_{AT} + \mathbf{\Theta}_{PP}\mathbf{S}_{PT}), \label{T_RT}
\end{align}
Defining the voltage vectors at the BS and the UE as $\mathbf{v}_{T}\triangleq\left[v_{T,1},v_{T,2},\ldots,v_{T,N_{T}}\right]^{T}\in\mathbb{C}^{N_{T}\times1}$ and $\mathbf{v}_{R}\triangleq\left[v_{R,1},v_{R,2},\ldots,v_{R,N_{R}}\right]^{T}\in\mathbb{C}^{N_{R}\times1}$ respectively, we have
\begin{align}
\mathbf{v}_{T}&=\mathbf{a}_{T}+\mathbf{b}_{T}, \label{V_T}\\ \mathbf{v}_{R}&=\mathbf{a}_{R}+\mathbf{b}_{R}. \label{V_R}
\end{align}
For matched source impedances, $\mathbf{\Gamma}_T=\mathbf{0}$, and \eqref{source_wave_vector} reduces to $\mathbf{b}_{s,T}=\mathbf{v}_{s,T}/2$. Further given (\ref{down_T}), (\ref{down_R}), (\ref{b_T}), (\ref{b_R}), (\ref{T_TT}), (\ref{T_RT}), (\ref{V_T}), and (\ref{V_R}),
we can relate $\mathbf{v}_R$ and $\mathbf{v}_T$ by
\begin{align}
\mathbf{v}_{R} &=(\mathbf{S}_{RT} + \mathbf{S}_{RA}(\mathbf{\Theta}_{AA}\mathbf{S}_{AT} + \mathbf{\Theta}_{AP}\mathbf{S}_{PT}) \notag \\
&\ \ \ + \mathbf{S}_{RP}(\mathbf{\Theta}_{PA}\mathbf{S}_{AT} + \mathbf{\Theta}_{PP}\mathbf{S}_{PT}))\mathbf{v}_{T},
\end{align}
where $\mathbf{v}_T$ and $\mathbf{v}_R$ can be defined as the transmitted signal at the BS and the received signal at the UE, respectively.

For uplink transmission, we apply the corresponding directional approximation and relate the voltage vector at the BS, i.e., $\mathbf{v}_{T}^\prime\triangleq\left[v_{T,1}^\prime,v_{T,2}^\prime,\ldots,v_{T,N_{T}}^\prime\right]^{T}\in\mathbb{C}^{N_{T}\times1}$ and the voltage vector at the UE, i.e., $\mathbf{v}_{R}^\prime\triangleq\left[v_{R,1}^\prime,v_{R,2}^\prime,\ldots,v_{R,N_{R}}^\prime\right]^{T}\in\mathbb{C}^{N_{R}\times1}$, by
\begin{align}
\mathbf{v}_{T}^\prime &=(\mathbf{S}_{TR} + \mathbf{S}_{TA}(\mathbf{\Theta}_{AA}\mathbf{S}_{AR} + \mathbf{\Theta}_{AP}\mathbf{S}_{PR}) \notag \\
&\ \ \ + \mathbf{S}_{TP}(\mathbf{\Theta}_{PA}\mathbf{S}_{AR} + \mathbf{\Theta}_{PP}\mathbf{S}_{PR}))\mathbf{v}_{R}^\prime,
\end{align}
where $\mathbf{v}_R^\prime$ and $\mathbf{v}_T^\prime$ can be defined as the transmitted signal and the received signal, respectively.

For local pilot reception in receive mode, the RF chains observe the active-port voltage $\mathbf{v}_A=\mathbf{a}_A+\mathbf{b}_A$. Here, $\mathbf{b}_A$ and $\mathbf{b}_P$ are the waves entering the impedance network from the active and passive antennas, respectively, while $\mathbf{a}_A=\mathbf{\Theta}_{AA}\mathbf{b}_A+\mathbf{\Theta}_{AP}\mathbf{b}_P$ is the wave returned by the network. Under the downlink assumptions, \eqref{sim_S} gives $\mathbf{b}_T=\mathbf{0}$, $\mathbf{b}_A=\mathbf{S}_{AT}\mathbf{a}_T$, and $\mathbf{b}_P=\mathbf{S}_{PT}\mathbf{a}_T$. Thus, \eqref{V_T} yields $\mathbf{a}_T=\mathbf{v}_T$. Combining these relations with \eqref{down_A} gives
\begin{equation}\label{active_receive_voltage}
\begin{aligned}
\mathbf{v}_A
&=(\mathbf{I}_{N_A}+\mathbf{\Theta}_{AA})\mathbf{b}_A
+\mathbf{\Theta}_{AP}\mathbf{b}_P\\
&=\big[(\mathbf{I}_{N_A}+\mathbf{\Theta}_{AA})\mathbf{S}_{AT}
+\mathbf{\Theta}_{AP}\mathbf{S}_{PT}\big]\mathbf{v}_T.
\end{aligned}
\end{equation}
For uplink reception, replacing $(\mathbf{S}_{AT},\mathbf{S}_{PT},\mathbf{v}_T)$ by $(\mathbf{S}_{AR},\mathbf{S}_{PR},\mathbf{v}_R^\prime)$ in \eqref{active_receive_voltage} yields the active-port voltage $\mathbf{v}_A^\prime$ as
\begin{equation}\label{active_receive_voltage_uplink}
\mathbf{v}_A^\prime=\big[(\mathbf{I}_{N_A}+\mathbf{\Theta}_{AA})\mathbf{S}_{AR}
+\mathbf{\Theta}_{AP}\mathbf{S}_{PR}\big]\mathbf{v}_R^\prime.
\end{equation}

\section{Proof of Proposition~\ref*{prop:state_observability}}\label{App. State Observability}
Full row rank of $\mathbf{S}_m^t$ gives $\mathbf{Y}_m^t(\mathbf{S}_m^t)^\dagger=\mathbf{B}^t\mathbf{X}_m$. Stacking these projections yields $\overline{\mathbf{B}}_T\mathbf{X}_m$. This map is injective exactly when \eqref{state_observability_rank} holds; otherwise, adding a nonzero null-space vector to any channel column leaves all noiseless pilot observations unchanged. Since $\overline{\mathbf{B}}_T$ has $TN_A$ rows, $TN_A\ge N_I$ is necessary.

To establish attainability for the fully-connected architecture under the reciprocal receive-mode network model, let $\mathbf{J}_A=[\mathbf{I}_{N_A},\mathbf{0}]$. Combining \eqref{receive_mode_operator} and \eqref{Theta_Y} gives

\begin{equation}\label{receive_operator_inverse}
\begin{aligned}
\mathbf{B}^t&=\mathbf{J}_A(\mathbf{I}_{N_I}+\mathbf{\Theta}^t)\\
&=2Y_0\mathbf{J}_A(Y_0\mathbf{I}_{N_I}+\mathbf{Y}^t)^{-1}.
\end{aligned}
\end{equation}

For a full-rank limiting construction, first set all tunable active-passive and passive-passive branch admittances and passive self-admittances to zero. With matched RF inputs, $\mathbf{B}^1=\mathbf{J}_A$, directly measuring the active channel rows. Partition the $N_P$ passive elements into $\lceil N_P/N_A\rceil$ groups of at most $N_A$ elements. For each additional scattering matrix configuration, pair the elements of one group with distinct active elements through a nonzero purely susceptive admittance $y=\mathrm{j}b$, where $b\in\mathbb{R}\setminus\{0\}$, setting the remaining purely susceptive admittances to zero. Each pair $(a,p)$ has the admittance block
\begin{equation}
\mathbf{Y}_{(a,p)}=
\begin{bmatrix}Y_0+y&-y\\-y&y\end{bmatrix}.
\end{equation}
By \eqref{receive_operator_inverse}, its active observation row is
\begin{equation}
\mathbf{b}_a^t=
\frac{2(Y_0+y)}{2Y_0+3y}\mathbf{e}_a^T+
\frac{2y}{2Y_0+3y}\mathbf{e}_p^T,
\end{equation}
where $\mathbf{e}_i$ is the $i$-th column of $\mathbf{I}_{N_I}$. Here, $a$ and $p$ denote the active and passive row positions in the active-first ordering. Subtracting the known active-row contribution leaves a nonzero multiple of the corresponding passive channel row. Thus, the stacked operator contains $N_I$ independent rows after elementary row operations, using $1+\lceil N_P/N_A\rceil=\lceil N_I/N_A\rceil$ scattering matrix configurations. The fully-connected architecture supplies the required active-passive pairings for any physical placement of the active elements. The receive-mode operator is continuous in the physical tunable admittances because $Y_0\mathbf{I}_{N_I}+\mathbf{Y}^t$ is nonsingular at the constructed scattering matrix configurations. Thus, full column rank is preserved when unused active-passive and passive-passive branch admittances and passive self-admittances are set to sufficiently small nonzero purely susceptive values. This realizes the same number of scattering matrix configurations within the fixed installed architecture, with all active-active branches still disabled in receive mode.

\section{Interconnection Counts and Receive-Mode Hardware Graphs}\label{App. Architecture Graphs}
We derive the interconnection counts reported in Table~\ref{tab:circuit_complexity} for the architectures and placements considered in Section~\ref{Sec. Arch}. Each installed self-admittance and each installed interconnection between an unordered pair of distinct elements contributes one TAC to $K_{cc}$. In receive mode, active-active interconnections are disabled, giving $K_{AA}^{\mathrm{rec}}=0$, whereas all installed active-passive and passive-passive interconnections remain enabled. Each enabled interconnection is counted once per unordered pair. The adjacency matrices use the physical element ordering $1,\ldots,N_I$. Their unit diagonal entries represent self-loops for graph processing and are excluded from the interconnection counts.

The closed-form counts below rely on two placement conditions. For centered placement, the active elements form an interior contiguous block, leaving passive elements on both sides. For uniform placement in the tridiagonal architecture, the spacing $s=\lfloor N_I/N_A\rfloor$ satisfies $s\geq 2$, so no two active elements are adjacent. Both conditions hold for the architecture comparisons in Table~\ref{tab:circuit_complexity} and the six illustrative examples below, which use $N_I=7$ and $N_A=3$.

Both the tridiagonal and arrowhead architectures have $N_I-1$ installed pairwise interconnections in addition to the $N_I$ self-admittances. Their total circuit complexity is therefore $K_{cc}=N_I+(N_I-1)=2N_I-1$, independent of active-element placement.

\subsection{Single-Connected and Fully-Connected Architectures}
In the single-connected architecture, each RIS element has only its self-admittance, giving $K_{cc}^{\mathrm{sc}}=N_I$. Since no interconnections exist between distinct elements, $K_{AP}^{\mathrm{rec}}=K_{PP}^{\mathrm{rec}}=0$ for all placements.

The fully-connected architecture has one self-admittance per element and one interconnection for every unordered pair of distinct elements. Disabling active-active interconnections in receive mode leaves all active-passive and passive-passive interconnections enabled. Thus, irrespective of active-element placement,
\begin{align}
K_{cc}^{\mathrm{fc}} &= N_I+\binom{N_I}{2}=\frac{N_I(N_I+1)}{2},\\
K_{AP}^{\mathrm{rec}} &= N_A N_P,\qquad
K_{PP}^{\mathrm{rec}} = \frac{N_P(N_P-1)}{2}.
\end{align}

\subsection{Tridiagonal Architecture}
The installed topology forms a chain with interconnections between adjacent elements, i.e., $(i,i+1)$ for $i=1,\ldots,N_I-1$. In receive mode, only branches connecting two active elements are disabled. The resulting adjacency matrix is
\begin{equation}\label{adj_tri_receive}
[\mathbf{A}_{\mathrm{adj}}^{\mathrm{tri}}]_{i,j}=
\begin{cases}
1, & i=j,\\
1, & |i-j|=1\ \text{and}\ \{i,j\}\not\subseteq\mathcal{A},\\
0, & \text{otherwise}.
\end{cases}
\end{equation}
The resulting active-passive and passive-passive interconnection counts depend on the active-element placement:
\begin{itemize}
\item \textbf{Edge:} The active elements form a contiguous block at one end of the chain, leaving a single active-passive boundary. Thus, $K_{AP}^{\mathrm{rec}}=1$. The $N_P$ passive elements form a single chain with $K_{PP}^{\mathrm{rec}}=N_P-1$ interconnections.
\item \textbf{Centered:} The interior active block is flanked by two passive subchains, each connected to the active block through one boundary interconnection. Thus, $K_{AP}^{\mathrm{rec}}=2$. If the two passive subchains contain $N_{P,1}$ and $N_{P,2}$ elements, respectively, their total number of interconnections is $K_{PP}^{\mathrm{rec}}=(N_{P,1}-1)+(N_{P,2}-1)=N_P-2$.
\item \textbf{Uniform:} The spacing $s\geq 2$ ensures that no two active elements are adjacent, so all installed chain interconnections remain enabled in receive mode. Element~1 has one passive neighbor, while each of the remaining $N_A-1$ active elements has two passive neighbors. Hence, $K_{AP}^{\mathrm{rec}}=1+2(N_A-1)=2N_A-1$. The remaining chain interconnections are between passive elements, giving $K_{PP}^{\mathrm{rec}}=(N_I-1)-K_{AP}^{\mathrm{rec}}=N_I-2N_A$.
\end{itemize}
For $N_I=7$ and $N_A=3$, \eqref{adj_tri_receive} gives the receive-mode adjacency matrices for the three placements.
\begin{itemize}
\item \textbf{Tridiagonal-Uniform:} $\mathcal{A}=\{1,3,5\}$.

\begin{equation}\label{app_adj_tri_uniform}
        \mathbf{A}_{\text{adj}}^{\text{tri-uni}} = 
        \begin{bmatrix}
        1 & 1 & 0 & 0 & 0 & 0 & 0 \\
        1 & 1 & 1 & 0 & 0 & 0 & 0 \\
        0 & 1 & 1 & 1 & 0 & 0 & 0 \\
        0 & 0 & 1 & 1 & 1 & 0 & 0 \\
        0 & 0 & 0 & 1 & 1 & 1 & 0 \\
        0 & 0 & 0 & 0 & 1 & 1 & 1 \\
        0 & 0 & 0 & 0 & 0 & 1 & 1 \\
        \end{bmatrix}
    \end{equation}

\item \textbf{Tridiagonal-Centered:} $\mathcal{A}=\{3,4,5\}$.
\begin{equation}\label{app_adj_tri_centered}
        \mathbf{A}_{\text{adj}}^{\text{tri-cent}} = 
        \left[\begin{array}{cc|ccc|cc}
        1 & 1 & 0 & 0 & 0 & 0 & 0 \\
        1 & 1 & 1 & 0 & 0 & 0 & 0 \\ \hline
        0 & 1 & 1 & 0 & 0 & 0 & 0 \\
        0 & 0 & 0 & 1 & 0 & 0 & 0 \\
        0 & 0 & 0 & 0 & 1 & 1 & 0 \\ \hline
        0 & 0 & 0 & 0 & 1 & 1 & 1 \\
        0 & 0 & 0 & 0 & 0 & 1 & 1 \\
        \end{array}\right]
    \end{equation}

\item \textbf{Tridiagonal-Edge:} $\mathcal{A}=\{1,2,3\}$.

\begin{equation}\label{app_adj_tri_edge}
        \mathbf{A}_{\text{adj}}^{\text{tri-edge}} = 
        \left[\begin{array}{ccc|cccc}
        1 & 0 & 0 & 0 & 0 & 0 & 0 \\
        0 & 1 & 0 & 0 & 0 & 0 & 0 \\
        0 & 0 & 1 & 1 & 0 & 0 & 0 \\ \hline
        0 & 0 & 1 & 1 & 1 & 0 & 0 \\
        0 & 0 & 0 & 1 & 1 & 1 & 0 \\
        0 & 0 & 0 & 0 & 1 & 1 & 1 \\
        0 & 0 & 0 & 0 & 0 & 1 & 1 \\
        \end{array}\right]
    \end{equation}

\end{itemize}

\subsection{Arrowhead Architecture}
The installed topology connects Element~1 to every other element, with no direct interconnections among Elements~2 to~$N_I$. The corresponding adjacency matrix is
\begin{equation}\label{adj_arrow_hardware}
[\mathbf{A}_{\mathrm{hw}}^{\mathrm{arrow}}]_{i,j}=
\begin{cases}
1, & i=j,\\
1, & i=1\ \text{or}\ j=1,\\
0, & \text{otherwise}.
\end{cases}
\end{equation}
Disabling active-active interconnections in receive mode yields the adjacency matrix
\begin{equation}\label{adj_arrow_receive}
[\mathbf{A}_{\mathrm{adj}}^{\mathrm{arrow}}]_{i,j}=
\begin{cases}
0, & i\ne j\ \text{and}\ \{i,j\}\subseteq\mathcal{A},\\
[\mathbf{A}_{\mathrm{hw}}^{\mathrm{arrow}}]_{i,j}, & \text{otherwise}.
\end{cases}
\end{equation}
The resulting receive-mode interconnection counts depend on whether the hub element (Element~1) is active or passive.
\begin{itemize}
\item \textbf{Edge and uniform:} Element~1 is active, so its $N_A-1$ interconnections with the other active elements are disabled. It remains directly interconnected with all $N_P$ passive elements, giving $K_{AP}^{\mathrm{rec}}=N_P$ and $K_{PP}^{\mathrm{rec}}=0$. Although these two placements have identical receive-mode interconnection counts, uniform placement distributes active observations across a larger portion of the aperture than edge placement.
\item \textbf{Centered:} Element~1 is passive and directly interconnected with all active elements and the other passive elements. Since no installed interconnection joins two active elements, all hub interconnections remain enabled in receive mode, giving $K_{AP}^{\mathrm{rec}}=N_A$ and $K_{PP}^{\mathrm{rec}}=N_P-1$.
\end{itemize}
For $N_I=7$ and $N_A=3$, \eqref{adj_arrow_receive} gives the receive-mode adjacency matrices for the three placements.
\begin{itemize}
\item \textbf{Arrowhead-Uniform:} $\mathcal{A}=\{1,3,5\}$.

\begin{equation}\label{app_adj_arrow_uniform}
        \mathbf{A}_{\text{adj}}^{\text{arrow-uni}} = 
        \begin{bmatrix}
        1 & 1 & 0 & 1 & 0 & 1 & 1 \\
        1 & 1 & 0 & 0 & 0 & 0 & 0 \\
        0 & 0 & 1 & 0 & 0 & 0 & 0 \\
        1 & 0 & 0 & 1 & 0 & 0 & 0 \\
        0 & 0 & 0 & 0 & 1 & 0 & 0 \\
        1 & 0 & 0 & 0 & 0 & 1 & 0 \\
        1 & 0 & 0 & 0 & 0 & 0 & 1 \\
        \end{bmatrix}
    \end{equation}

\item \textbf{Arrowhead-Centered:} $\mathcal{A}=\{3,4,5\}$.
\begin{equation}\label{app_adj_arrow_centered}
        \mathbf{A}_{\text{adj}}^{\text{arrow-cent}} = 
        \left[\begin{array}{cc|ccc|cc}
        1 & 1 & 1 & 1 & 1 & 1 & 1 \\
        1 & 1 & 0 & 0 & 0 & 0 & 0 \\ \hline
        1 & 0 & 1 & 0 & 0 & 0 & 0 \\
        1 & 0 & 0 & 1 & 0 & 0 & 0 \\
        1 & 0 & 0 & 0 & 1 & 0 & 0 \\ \hline
        1 & 0 & 0 & 0 & 0 & 1 & 0 \\
        1 & 0 & 0 & 0 & 0 & 0 & 1 \\
        \end{array}\right]
    \end{equation}

\item \textbf{Arrowhead-Edge:} $\mathcal{A}=\{1,2,3\}$.

\begin{equation}\label{app_adj_arrow_edge}
        \mathbf{A}_{\text{adj}}^{\text{arrow-edge}} = 
        \left[\begin{array}{ccc|cccc}
        1 & 0 & 0 & 1 & 1 & 1 & 1 \\
        0 & 1 & 0 & 0 & 0 & 0 & 0 \\
        0 & 0 & 1 & 0 & 0 & 0 & 0 \\ \hline
        1 & 0 & 0 & 1 & 0 & 0 & 0 \\
        1 & 0 & 0 & 0 & 1 & 0 & 0 \\
        1 & 0 & 0 & 0 & 0 & 1 & 0 \\
        1 & 0 & 0 & 0 & 0 & 0 & 1 \\
        \end{array}\right]
    \end{equation}

\end{itemize}

The matrices retain the fixed active-passive and passive-passive interconnections in both operating modes. In reflective mode, the installed active-active branches are also available. The diagonal self-loops in these graph representations do not imply physical information exchange between distinct active ports.

\section{Proof of Proposition~\ref*{prop:overhead_bound}}\label{App. Port Coverage}

Let $c_{\mathrm{port}}$ denote the starting port offset and $i\in\{1,\ldots,n\}$ denote the consecutive symbol index. The excited ports are
\begin{equation}
\begin{aligned}
\mathcal{E}_{\mathrm{tx}}^{i}
&=\big\{1+(c_{\mathrm{port}}+(i-1)L_p+k-1)\bmod N_{\mathrm{tx}}\\
&\qquad\mid k=1,\ldots,L_p\big\}.
\end{aligned}
\end{equation}

Their union is a relabeling of the residues of $nL_p$ consecutive integers modulo $N_{\mathrm{tx}}$, and therefore has cardinality $\min(nL_p,N_{\mathrm{tx}})$. All ports are covered if and only if $nL_p\ge N_{\mathrm{tx}}$, giving the minimum $n=\lceil N_{\mathrm{tx}}/L_p\rceil$. Substituting the downlink or uplink array size and pilot count yields the stated bounds. Since the union combines port excitations over symbols and pilot subcarriers, the derived bounds ensure at least one excitation of every transmit port, but do not guarantee complete transmit-port coverage at each individual subcarrier.

\bibliographystyle{IEEEtran}
\bibliography{refer}

\end{document}